\documentclass[aps,prb,reprint,superscriptaddress]{revtex4-2}

\usepackage{amsmath,amssymb,bm,comment}
\usepackage{graphicx}
\usepackage[breaklinks=true]{hyperref}
\usepackage{dcolumn}
\usepackage{bbm}
\usepackage{xcolor,bm}
\usepackage[normalem]{ulem}
\hypersetup{colorlinks=true,citecolor=blue,linkcolor=blue,urlcolor=blue}

\usepackage{tabularx}

\newcommand{\nn}{ \nonumber\\ }
\newcommand{\dw}{ \downarrow }
\newcommand{\up}{ \uparrow }

\newcommand{\kk}{ {\bm{k}} }
\newcommand{\qq}{ {\bm{q}} }
\newcommand{\pp}{ {\bm{p}} }
\newcommand{\rr}{ {\bm{r}} }

\newcommand{\Gzero}{G_{0}}

\begin{document}

\title{
Locally noncentrosymmetric superconductivity from staggered chirality}

\author{Kazumasa Hattori}
\affiliation{Department of Physics, Tokyo Metropolitan University, Hachioji, Tokyo 192-0397, Japan}
\author{Rikuto Oiwa}
\affiliation{Department of Physics, Hokkaido University, Sapporo 060-0810, Japan}
\author{Hiroaki Kusunose}
\affiliation{Department of Physics, Meiji University, Kawasaki 214-8571, Japan}

\date{\today}

\begin{abstract}
We propose and analyze a minimal three-dimensional tight-binding model of a locally noncentrosymmetric superconductor in which $[001]$-oriented chains carry alternating chirality. The resulting Ising-type antisymmetric spin--orbit interaction changes sign on neighboring chains while preserving global inversion symmetry. Within a weak-coupling approach, we derive the linearized gap equation for finite center-of-mass momentum $\qq$ and determine temperature--magnetic field ($T$--$\bm{h}$) phase diagrams. For in-plane fields ($\bm{h}\parallel[100]$), a pair-density-wave state with chain-odd structure emerges, whereas for fields along the chain ($\bm{h}\parallel[001]$)  the quasi-one-dimensional Fermi-surface geometry strongly favors finite-$\qq$ Cooper pairing. We clarify the role of the alternating chirality and discuss material implications.
\end{abstract}

\maketitle

\section{Introduction}

Unconventional superconductivity has provided a fertile arena to explore how crystal symmetry, spin--orbit coupling (SOC), and electronic correlations cooperate to form Cooper pairs beyond the BCS $s$-wave paradigm \cite{SigristUeda1991}.  
The classification of superconducting states by parity, spin, and orbital
structure \cite{SigristUeda1991}, together with the topology of their nodes
\cite{SatoAndo2017}, has played a central role in the study of
correlated-electron superconductors \cite{Scalapino2012}, because the gap
structure governs low-temperature thermodynamics, electromagnetic responses,
and topological excitations.  

A particularly rich setting is provided by crystals without global inversion symmetry, i.e., noncentrosymmetric superconductors (NCSs) \cite{Bauer2004CePt3Si}. In NCSs, spin-orbit coupling lifts the spin degeneracy in the normal state band structure \cite{BauerSigristBook,Smidman2017}. This leads to mixing  between the even-parity (spin-singlet) and odd-parity (spin-triplet) Cooper channels  \cite{GorkovRashba2001,Frigeri2004,Fujimoto2007}. Such spin-split bands are described by an antisymmetric spin--orbit
interaction (SOI), typically of Rashba or Dresselhaus form.  Broken inversion symmetry also permits superconducting magnetoelectric effects \cite{Edelstein1995} and topologically nontrivial phases supporting Majorana boundary or vortex states \cite{SatoFujimoto2009,SchnyderRyu2011}. Under magnetic fields, NCSs can develop finite-momentum helical pairing states \cite{Kaur2005,AgterbergKaur2007}, while the associated SOC  modifies the spin response of Cooper pairs and can reduce paramagnetic pair breaking \cite{Frigeri2004,Kaur2005}.

A closely related yet distinct class is {\it locally} noncentrosymmetric (L-NCS) systems, in which inversion symmetry is broken on each sublattice or sublayer but is restored globally \cite{FischerLoderSigrist2011}. See also a recent review \cite{FischerSigristAgterbergYanase2023}.   Artificial Rashba superlattices and crystals with alternately mirror- or inversion-asymmetric sublattices realize such situations.  The sublattice-staggered SOI then allows parity-mixed superconductivity inside each sublattice consistent with an overall centrosymmetric space group. Under in-plane magnetic fields it naturally stabilizes layer-odd pair-density-wave (PDW) states, in which the superconducting
order parameter changes sign between inversion-related layers \cite{Maruyama2012,Yoshida2012,NakamuraYanase2017}.

Recently, an order-parameter language based on multipole and toroidal multipole expansion has been formulated to classify the symmetry of crystals and complex multipolar orders \cite{HayamiYatsushiroYanagiKusunose2018,KusunoseOiwaHayami2020}. In this context, the Rashba SOI transforms in the same way as an electric polarization, while the cubic Dresselhaus SOI belongs to an electric-octupole sector. They are both electric multipoles. A distinct source of noncentrosymmetricity is provided by {even-rank} electric-toroidal multipoles. Among them, the electric-toroidal monopole $\Gzero$ is the pseudoscalar that diagnoses structural {\it chirality} \cite{Barron1986}: $\Gzero$ is odd under spatial inversion and even under time reversal, as is structural chirality \cite{Kishine2022}. Thus, it provides a compact measure of structural handedness \cite{OiwaKusunose2022,Ishitobi2026}. {The presence of $G_0$ allows a hedgehog-type SOI, whose isotropic continuum form is $\bm p\cdot\bm\sigma$; crystal anisotropy and mixing with higher multipoles can make the spin and chiral phonon \cite{Kishine2020,Matsubara2026} splitting anisotropic.} {First-principles studies have also revealed hidden spin polarization associated with locally chiral subunits in inversion-symmetric ferroaxial materials \cite{Bhowal2024}.}

Staggering the sign of $\Gzero$ on a lattice produces an alternating chirality pattern that preserves global inversion while locally breaking it. Such a situation is another realization of L-NCS systems. Related forms of staggered chirality have recently attracted increasing
attention. {A recent experiment demonstrated that the compensated local
handedness of antiferrochiral BPO$_4$ can be dynamically
uncompensated by terahertz excitation, producing a transient chiral state} \cite{Zeng2025PhotoChirality}. In multipole theory, some antiferroic quadrupole orders are known to host staggered chirality in the diamond structure \cite{Ishitobi2019}. 

The purpose of this paper is to explore superconductivity in the presence
of staggered chirality. We examine its magnetic-field dependence, including
PDW and finite-$\qq$ superconducting states, and identify crystallographic
settings in which this scenario may be realized. This setting extends the concept of L-NCS superconductivity to
quasi-one-dimensional systems composed of alternating chiral chains. 

This paper is organized as follows. In Sec.~\ref{sec:Model}, we formulate
a minimal tight-binding model for chains with staggered $\Gzero$ and derive
the BCS gap equation for Cooper pairs with a general center-of-mass momentum
$\qq$. Section~\ref{sec:Results} presents the superconducting phase diagrams
under magnetic fields. In Sec.~\ref{sec:Discussion}, we discuss the underlying
mechanisms in comparison with L-NCS superconductivity in Rashba systems and
examine possible crystallographic and material realizations of alternating
chirality. Finally, Sec.~\ref{sec:Summary} summarizes our results.

\begin{figure}[t]
  \centering
\includegraphics[width=0.45\textwidth]{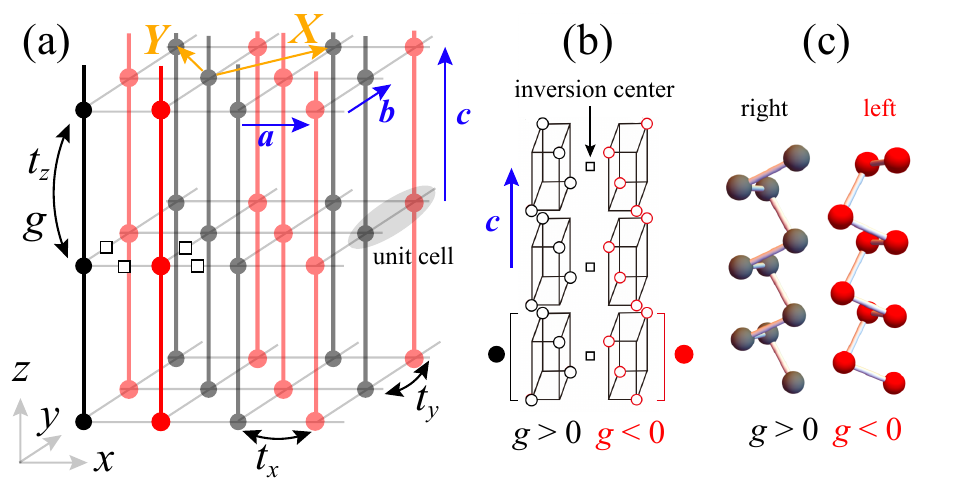}
  \caption{(a) A staggered $D_2$ chiral chain model with the space group $Cmme$ ($D_{2h}^{21}$, No. 67). Circles represent ``atoms''. Two kinds of chains {(black and red) with the lattice constant $c=|\bm{c}|$ along the $z$ direction} correspond to different sign of electric toroidal monopole $G_0$ and thus different sign of the SOI $g$. Some of {the} inversion centers between the two different-colored chains are indicated by an open square. The distances between {the neighboring chains are $a=|\bm{a}|$ and $b=|\bm{b}|$ for the $x$ and $y$ directions, respectively.} The primitive translational vectors are $\bm{X}=\bm{a}+\bm{b}$, $\bm{Y}=-\bm{a}+\bm{b}$, and $\bm{c}$, and the unit cell is indicated by a shaded oval. 
  (b) An example for the alternating $D_2$ chains. Each distorted tetrahedron corresponds to a single site in (a). (c) Right- (gray) and left-handed (red) 3-fold helical chains. }
  \label{fig:1}
\end{figure}

\section{Model} \label{sec:Model}
In this section, we introduce our model consisting of a stack of quasi-one-dimensional chains running along the crystallographic $c$ (taken as the $z$) axis as shown in Fig.~\ref{fig:1}(a). 
There are two types of chains carrying opposite electric-toroidal
monopoles, $G_0>0$ and $G_0<0$. These chains are alternately stacked as illustrated in black and red chains in Fig.~\ref{fig:1}(a). 
The staggered $G_0$ originates from the crystal structure. A simple example for the space group $Cmme$ ($D_{2h}^{21}$ No. 67) is shown in Fig.~\ref{fig:1}(b), where a single site in Fig.~\ref{fig:1}(a) is regarded as a distorted tetrahedron with $D_2$ point group symmetry at the center of it. Note this is not $D_{2h}$ but $D_2$ and that this tetrahedron has no inversion center and no mirror symmetries \cite{Matsubara2026}. The two mirror-related copies are illustrated in Fig.~\ref{fig:1}(b). By definition, the distorted tetrahedron has a finite $G_0$ and sgn$(G_0)$ is reversed by the inversion or mirror operations. We arrange the alternating chains such that inversion centers lie between chains of opposite chirality as indicated by squares in Fig.~\ref{fig:1}(a). Note that there are no inversion centers inside each chain. 

As a visually clearer model, one can also consider two kinds of helical chains with the left- and right-handed helicity [Fig.~\ref{fig:1}(c)] with $G_0$ and $-G_0$, respectively. Such a model can be in principle constructed in a similar way to that in the following. However, helical structure requires sublattice degrees of freedom, and thus makes the model  more complex. Thus, to make our discussion as simple as possible, we use the $D_2$ model in this paper.

In the following, we will explain basic properties of single chain with $D_2$ symmetry. Then, we will introduce our model Hamiltonian with alternating $D_2$ chains. In the final part of this section, we summarize our formalism to analyze superconductivity with finite-momentum Cooper pairs. Throughout this paper, we use the unit $\hbar=1$.

\begin{figure}[t]
  \centering
\includegraphics[width=0.45\textwidth]{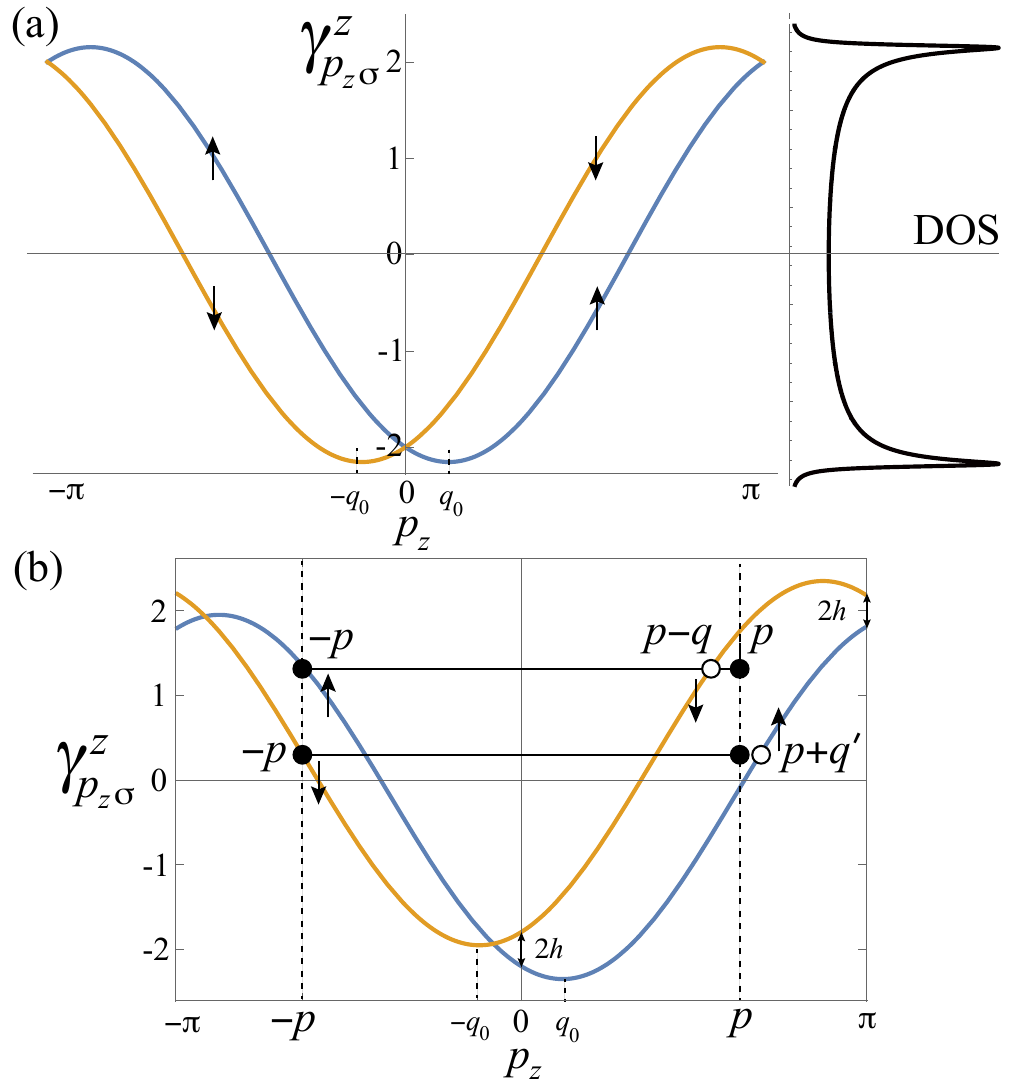}
  \caption{(a) Left: energy dispersion $\gamma_{p_z\sigma}^z(h=0)$ as a function of $p_z$ and right: density of states (DOS) for $t_z=1$ and $g=0.4$. The $z$ component of spin is a good quantum number and indicated by blue ($\sigma=\uparrow$) and orange ($\sigma=\dw$). The band bottoms are located at $p_z=\pm q_0={\rm arctan} (g/t_z)$. (b) Energy dispersion $\gamma_{p_z\sigma}^z(h)$ as a function of $p_z$ for $t_z=1$, $g=0.4$, and $h=0.2$. The shift wavevectors $q$ and $q'$ defined by the relations $\gamma_{-p\up}^z(h)=\gamma_{p-q\dw}^z(h)$ and  $\gamma_{-p\dw}^z(h)=\gamma_{p+q'\uparrow}^z(h)$ are illustrated for $p>0$.}
  \label{fig:2}
\end{figure}

\subsection{Single $D_2$ chain}
{The} Hamiltonian for {a} one-dimensional {(1D)} chiral chain model with local $D_2$ symmetry is given by 
\begin{align}
	H_{\rm{1D}}&=\sum_{i,\sigma} \Big\{\Big[(-t_z+ig\sigma)a_{i\sigma }^\dag a_{i+c\sigma}+ {\rm h.c.}\Big]-h a_{i\sigma}^\dag \sigma a_{i\sigma} \Big\}\nn
	&=\sum_{p_z,\sigma}[-2t_z\cos p_z-(2g\sin p_z+h)\sigma]a_{p_z\sigma }^\dag a_{p_z\sigma} \nn
	&\equiv \sum_{p_z,\sigma}\gamma^z_{p_z\sigma}(h)a_{p_z\sigma }^\dag a_{p_z\sigma}. \label{eq:1dmode}
\end{align}
Here, $t_z$ is the nearest-neighbor (NN) hopping along the $z$ axis with the lattice constant $c=|\bm{c}|=1$, $g$ is the Ising-type SOI present in the $D_2$ symmetry, and $\bm{h}=(0,0,h)$ is magnetic field along the $z$ axis. {The Zeeman coefficient is absorbed into $\bm h$, which therefore has
units of energy.} Hereafter we take $t_z=1$ as a unit of energy. $a_{i\sigma}$ is the electron annihilation operator at the site $i$ along the $z$ direction with the spin $\sigma = \up, \dw$. In the second line in Eq.~(\ref{eq:1dmode}), the Fourier transform $a_{p_z\sigma}$ has been introduced, where $p_z$ is the wavenumber along the $z$ axis. For simplicity we set the magnetic field along the $z$ direction. {A related quasi-one-dimensional staggered Ising-type SOI has been proposed for Li$_{0.9}$Mo$_6$O$_{17}$ \cite{Platt2016}. The quasi-one-dimensional low-energy electronic structure has been studied \cite{Chudzinski2012}, while a triplet superconducting instability was obtained in a weak-coupling model \cite{Cho2015}.
}

A typical dispersion $\gamma_{p_z\sigma}^z(0)$ and the corresponding density of states (DOS) for $h=0$ are shown in Fig.~\ref{fig:2}(a). Owing to finite $g$, the electron dispersion shows spin-split bands with $\gamma_{p_z\up}^z(0)=\gamma_{-p_z\dw}^z(0)\ne \gamma_{p_z\dw}^z(0)=\gamma_{-p_z\up}^z(0)$ except for special wavenumbers $p_z=0$ and $\pi$. When $g\to -g$, the spins indicated in Fig.~\ref{fig:2}(a) are reversed. Such ``chiral" splitting in the energy dispersion is a consequence of the presence of electric toroidal monopole $G_0\sim \pp\cdot \boldsymbol{\sigma}\sim p_z\sigma$ in the $p_z$ dependence of their dispersion. Here, $\pp=(p_x,p_y,p_z)$ and $\boldsymbol{\sigma}=(\sigma_x,\sigma_y,\sigma_z)$ are the wavenumber and spin, respectively. Note that $G_0$ and electric toroidal quadrupole $G_u\sim p_z\sigma_z$ are classified in the same irreducible representation and are hybridized in uniaxial systems \cite{OiwaKusunose2022}.

When magnetic field is applied, $\gamma_{p\up}^z(h)\ne \gamma_{-p\dw}^z(h)$. See Fig.~\ref{fig:2}(b).  Instead, the $-p\up$ ($-p\dw$) state has the same energy as
the $p-q\dw$ ($p+q'\up$) state. For $|h| \ll 1$ and assuming $p>0$, 
\begin{align}
\gamma_{-p\up }^z(h)&=\gamma_{p-q\dw}^z(h)
\quad &{\rm with}\quad  q\simeq \frac{h}{\sin p+g \cos p},\ \\
\gamma_{-p\dw }^z(h)&=\gamma_{p+q'\up}^z(h)
\quad &{\rm with}\quad  q'\simeq \frac{h}{\sin p-g \cos p}.
\end{align} 
Note that the band bottom positions $\pm q_0$ are independent of $h$ with $q_0={\rm arctan}(g/t_z)$. 
In Sec.~\ref{sec:finiteQ}, we will analyze finite-$q$ Cooper pairs and discuss temperature-magnetic field superconducting phase diagram in Sec.~\ref{sec:Results}. There, superconductivity with finite-$q$ Cooper pairs induced by magnetic field appears.

\subsection{Three-dimensional alternating $D_2$ chain model} \label{sec:IIB}
Now, we introduce {a} three-dimensional alternating $D_2$ chiral{-}chain model. As explained above, the neighboring chains have opposite signs of $g$, reflecting the staggered $\Gzero$. {Assuming the quasi-one-dimensional limit, we retain only the
chain-direction Ising component $g\sin p_z\sigma_z$ of the SOI.
We neglect spin-dependent interchain hopping and the associated
in-plane SOI components, thereby constructing a minimal model that
preserves the $z$ component of spin for a magnetic field along the chain direction.}

Consider alternating $\{g,-g\}$ arrangement of the one-dimensional $D_2$ chiral chains possessing inversion center between the two chains (open square) as shown in Fig.~\ref{fig:1}(a). We label the chain with $g>0$ by $+$ and $g<0$ by $-$ and the electrons on the $\pm$ chain $a_{\rr,\pm,\sigma}$, where the unit cell position $\rr$ is labeled by that for the site at the $+$ chain. The NN sites between $+$ and $-$ chains are on the $xy$ plane and the hopping matrix elements are defined as $t_x$ and $t_y$ for the $x$ and $y$ direction, respectively. We set $|\bm{a}|=|\bm{b}|=|\bm{c}|=1$ as unit of length and assume the magnetic field $\bm{h}$ is along the $z$ direction. Some details of the following discussions are shown in Appendix~\ref{app:A} and the results for  $\bm{h}$ in the $xy$ plane are summarized in Appendix~\ref{app:B}. 

{Throughout this work, we restrict ourselves to the Pauli-limited regime and neglect orbital pair breaking. This approximation allows us to isolate the effects of the Zeeman coupling and staggered 
{SOI} in the quasi-one-dimensional limit. Orbital effects, particularly for magnetic fields perpendicular to the chains, may compete with the superconducting states discussed here and require a separate treatment including the orbital coupling to the magnetic field.}

 {Under this set up, the Hamiltonian is given by} 
\begin{align}
	H_\parallel=&\sum_{\rr,\sigma}\Bigg\{ \sum_{\lambda=\pm}{\Big[(-t_z+ig\lambda \sigma)a_{\rr,\lambda,\sigma }^\dag a_{\rr+\bm{c},\lambda,\sigma} +\ \rm{h.c.}\Big]}\nn
	&\hspace{0.3cm}	-t_x(a_{\rr,+,\sigma }^\dag a_{\rr-{\bm Y},-,\sigma} + a_{\rr,+,\sigma }^\dag a_{\rr-{\bm X},-,\sigma} +{\rm h.c.})\nn
	&\hspace{0.3cm}	-t_y(a_{\rr,+,\sigma }^\dag a_{\rr,-,\sigma} +a_{\rr,+,\sigma }^\dag a_{\rr-{\bm X}-{\bm Y},-,\sigma} +{\rm h.c.})
	\Bigg\}\nn
	&\hspace{0.3cm}	-\sum_{\rr,\sigma}\sum_{\lambda=\pm}(h\sigma+\mu)a_{\rr,\lambda,\sigma }^\dag a_{\rr,\lambda,\sigma}.\label{eq:H3d}
\end{align}
Here, we denote the positions of the NN sites of $\rr$ as \{$\rr-\bm{Y}$, $\rr-\bm{X}$\}, \{$\rr$, $\rr-\bm{X}-\bm{Y}$\}, and $\rr+\bm{c}$ for the $x$, $y$, and $z$ direction, respectively. We have introduced the chemical potential $\mu$. 
The Brillouin zone is spanned by the reciprocal lattice vectors
$\bm b_{1,2,3}$ satisfying
$\bm b_1\cdot\bm X=\bm b_2\cdot\bm Y
=\bm b_3\cdot\bm c=2\pi$ and
$\bm b_1\cdot\bm Y=\bm b_2\cdot\bm X=0$.
We parameterize the wavevector as
$
\pp=\frac{p_X}{2\pi}\bm b_1
+\frac{p_Y}{2\pi}\bm b_2
+\frac{p_z}{2\pi}\bm b_3,
$
so that $p_X=\pp\cdot\bm X$, $p_Y=\pp\cdot\bm Y$, and
$p_z=\pp\cdot\bm c$. The Fourier transform leads to 
	$H_\parallel=\sum_{\pp}\vec{a}^\dag_{\pp} H_{\pp}^\parallel \vec{a}_{\pp}$ with 
	$\vec{a}^\dag_{\pp} \equiv (a_{\pp,+,\up}^\dag,
		a_{{\pp},+,\dw}^\dag,
		a_{{\pp},-,\up}^\dag,
		a_{{\pp},-,\dw}^\dag)$. Here, 
4 $\times$ 4 Hamiltonian matrix is given by  
\begin{align}
H_{\pp}^\parallel=
	\begin{bmatrix}
		\epsilon_{\pp\up}(h) & 0 & \gamma_\pp \theta_{\pp}^* & 0\\
		0 & \epsilon_{\pp\dw}(h) & 0 & \gamma_\pp \theta_{\pp}^*\\
		\gamma_\pp \theta_{\pp} & 0 & \epsilon_{\pp \dw}(-h) & 0\\
		0 & \gamma_\pp \theta_{\pp} & 0 & \epsilon_{\pp \up}(-h)
	\end{bmatrix}\label{eq:Hkparallel}
\end{align}
with $\theta_{\pp}=e^{i(p_X+p_Y)/2}$ and 
\begin{align}
\epsilon_{\pp\sigma}(h)&=\gamma_{p_z\sigma}^z(0)-\mu-h\sigma= -2 \left[Z_\pp+\left(G_\pp+\frac{h}{2}\right)\sigma\right],\nn
	\gamma_\pp &=-2\Big(t_x \cos\frac{p_X-p_Y}{2}+t_y \cos\frac{p_X+p_Y}{2} 
	\Big)\equiv -2 T_\pp.
\end{align}
For later purposes, we have introduced $Z_{\pp}$, $G_{\pp}$, and $T_{\pp}$ as 
\begin{align}
	Z_\pp&\equiv t_z\cos p_z+\frac{\mu}{2},\quad 
	G_\pp\equiv g\sin p_z, \label{eq:ZG}\\
	T_\pp&\equiv t_x \cos\frac{p_X-p_Y}{2}+t_y \cos\frac{p_X+p_Y}{2}.\label{eq:T}
\end{align}

\begin{figure}[tb]
\begin{center}
\includegraphics[width=0.48\textwidth]{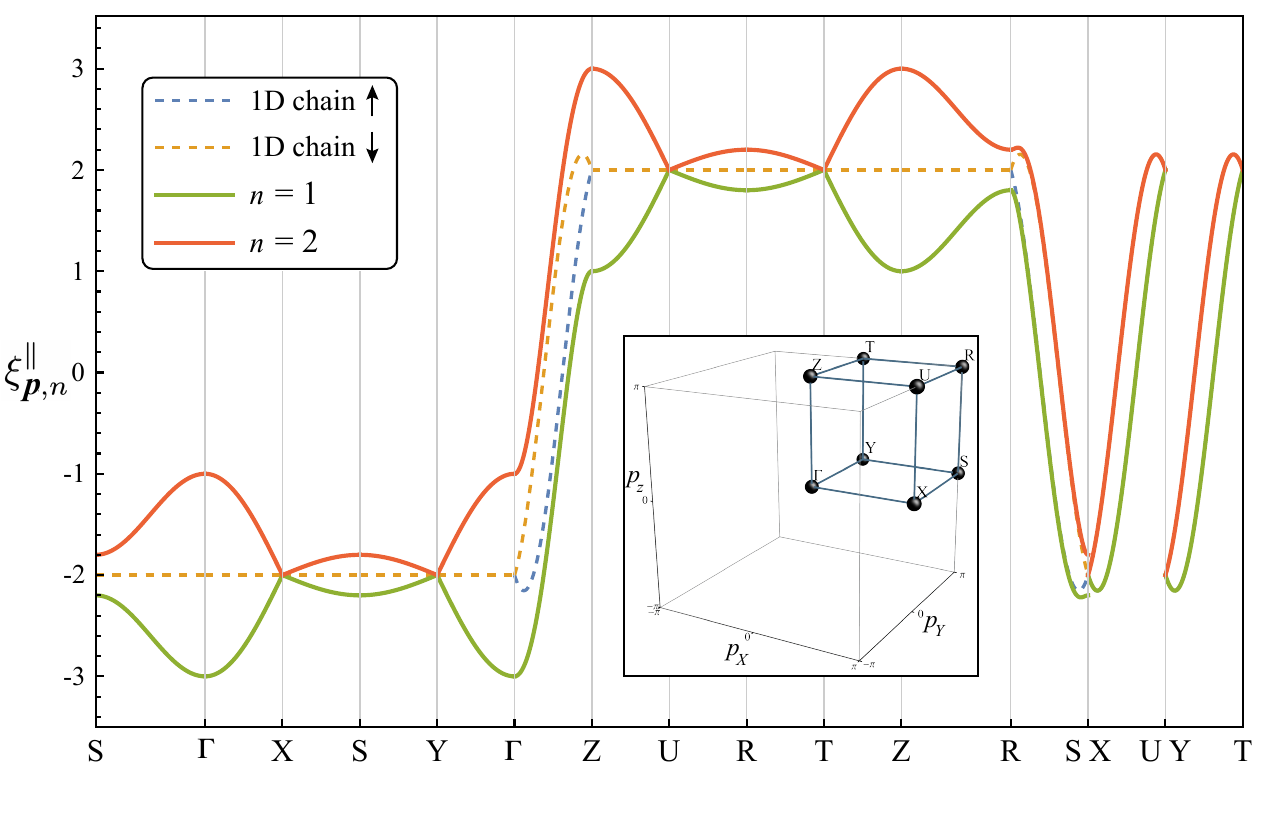}
\end{center}
\caption{One-particle energy dispersion $\xi_{\kk,1}^\parallel$ (green) and $\xi_{\kk,2}^\parallel$ (orange) along the symmetry lines for $t_z=1$, $t_x=0.3$, $t_y=0.2$, $g=0.4$, {$\mu=0$}, and $h=0$. The high-symmetry $\bm{p}$ points are shown in the inset. Dashed lines are $\gamma^z_{p_z,\sigma}$ for the single one-dimensional (1D) $D_2$ chain, where the dispersions for the spin $\uparrow$ and $\downarrow$ are spin-split due to the lack of the inversion symmetry.}
\label{fig:3}
\end{figure}

The energy dispersion $\xi^\parallel_{\pp,n,\sigma}$ is easily calculated via diagonalizing 2$\times$2 block Hamiltonian
\begin{align}
	{\mathcal H}^\parallel_{\pp\sigma} \equiv \begin{bmatrix}
		\epsilon_{\pp\sigma}(h) & \gamma_\pp \theta_\pp^* \\
		\gamma_\pp \theta_\pp & \epsilon_{\pp,\bar{\sigma}}(-h)
	\end{bmatrix},
\end{align}
and one obtains 
\begin{align}
	\xi^\parallel_{\pp,n,\sigma}&=\frac{1}{2}\Bigg[\epsilon_{\pp\sigma}(h)+\epsilon_{\pp\bar{\sigma}}(-h)\nn
	&+(-1)^n\sqrt{[\epsilon_{\pp\sigma}(h)-\epsilon_{\pp\bar{\sigma}}(-h)]^2+4\gamma_\pp^2}\Bigg]\nn
	&= -2Z_\pp-h\sigma+2(-1)^n\sqrt{T_\pp^2+G_\pp^2}.
\end{align}
Note that there is two-fold degeneracy $\xi^\parallel_{\pp,n,\sigma}=\xi_{\pp,n}^\parallel$ for $h=0$ owing to the presence of the space-inversion and the time-reversal symmetry. The dispersions $\xi_{\pp,1,2}^\parallel$ are shown for $t_z=1$, $t_x=0.3$, $t_y=0.2$, $g=0.4$, {$\mu=0$}, and $h=0$ in Fig.~\ref{fig:3}. The dimensionless momenta are related by $p_X=p_x+p_y$ and $p_Y=-p_x+p_y$. Thus, $p_X$ and $p_Y$ are reciprocal coordinates associated with the primitive translations $\bm X$ and $\bm Y$, rather than Cartesian wave-vector components along the $x$ and $y$ directions. See Fig.~\ref{fig:1}(a). {In the present NN model, band touching occurs along nodal lines
specified by $T_{\pp}=0$ at $p_z=0$ and $\pi$, which pass through,
for example, the X and Y points.}

\begin{figure}[th]
\begin{center}
\includegraphics[width=0.48\textwidth]{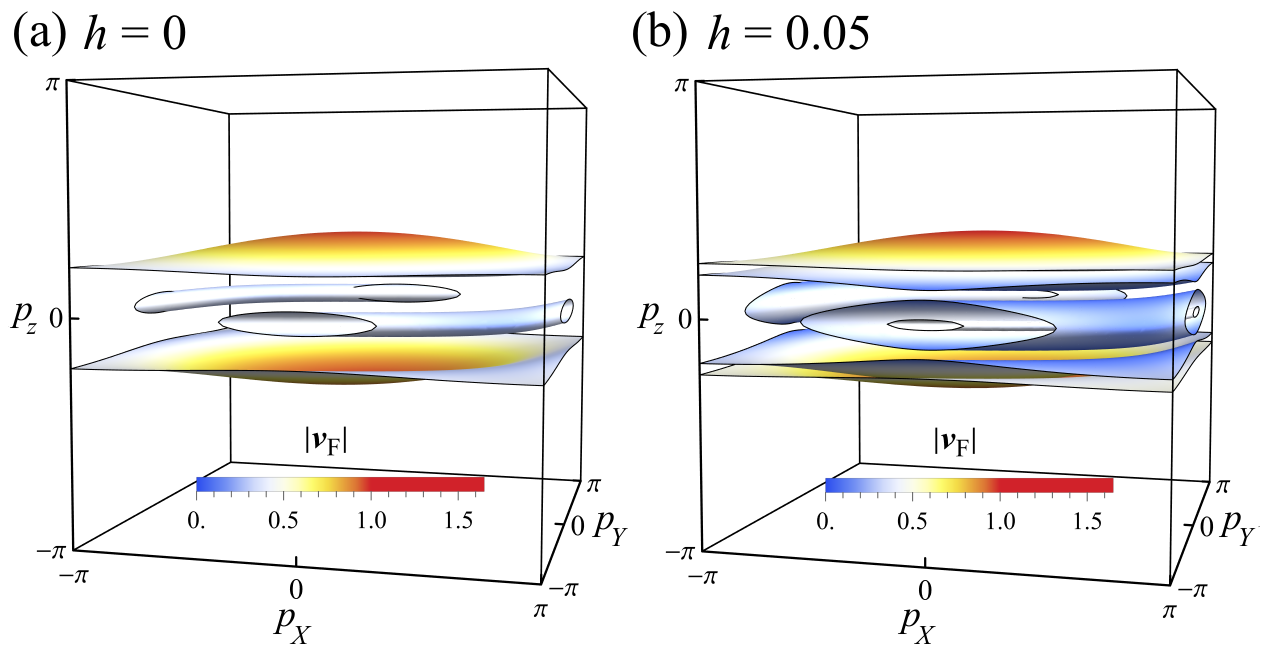}
\end{center}

\caption{Fermi surfaces for $\mu=-2.1$, $t_x=0.3$, $t_y=0.2$, and $g=0.4$. (a) $h=0$ and (b) $\bm{h}=(0,0,h)$ with $h=0.05$ . Color represents the magnitude of the Fermi velocity $|{\bm v}_{\rm F}|$, where 
$ |{\bm v}_{\rm F}(\pp,n,\sigma)|^2=
 \sum_{i=x,y,z}(\partial \xi^\parallel_{\pp,n,\sigma}/\partial p_{i})^2|_{{\bm p} {\ \rm on\ FS}}
=
 2\sum_{i=X,Y}(\partial \xi^\parallel_{\pp,n,\sigma}/\partial p_{i})^2|_{{\bm p} {\ \rm on\ FS}}
+(\partial \xi^\parallel_{\pp,n,\sigma}/\partial p_{z})^2|_{{\bm p} {\ \rm on\ FS}}
$.}
\label{fig:4}
\end{figure}

{Figure~\ref{fig:4}(a) shows the Fermi surfaces (FSs) for $\mu=-2.1$, with the same hopping and SOI parameters as in Fig.~\ref{fig:3}.} We use this parameter set throughout the paper because it yields
quasi-one-dimensional electronic states with only the $n=1$ band
crossing the Fermi level. There are two kinds of FSs. One is directly related to the single-chain model and has almost flat FSs perpendicular to the $p_z$ axis. This is the main FS for $\mu=-2.1$. The other one is the tube-shaped FS near $p_z=0$. This originates from the band touching as mentioned above. {This nodal-line structure is specific to the minimal NN model and may
be modified by additional interchain hoppings. The small tubular FS is
not essential to the superconducting mechanisms discussed below.} When $h$ is finite, the spin degeneracy is lifted and the dispersions for the spin up and down are split by $\pm h$. This Zeeman splitting readily leads to two FS sheets  and they are shown in Fig.~\ref{fig:4}(b) for $h=0.05$ as a representative example. As $h$ increases  further, the tube-type FS and flat FS merge (not shown). 


Since $h$ equally appears in the diagonal elements, the eigenvectors $\bm{u}_{\pp,n,\sigma}\equiv {^{\rm T}}(x^+_{\pp n\sigma},x^-_{\pp n\sigma})$ do not depend on $h$ as determined by 
\begin{align}
	\begin{bmatrix}
		-G_\pp\sigma & -T_\pp \theta_\pp^* \\
		-T_\pp \theta_\pp & G_\pp\sigma
	\end{bmatrix}
	\begin{bmatrix}
		x^+_{\pp n\sigma}\\
		x^-_{\pp n\sigma}
	\end{bmatrix}
	=(-1)^n A_\pp
		\begin{bmatrix}
		x^+_{\pp n\sigma}\\
		x^-_{\pp n\sigma}
	\end{bmatrix},\label{eq:eigenvalueq}
\end{align}
where $A_\pp\equiv \sqrt{T_\pp^2+G_\pp^2}$. The eigenvectors are denoted as $\bm{u}_{\pp,n\sigma}$ and listed in Appendix~\ref{app:A}. The band electron annihilation operators $b_{\pp,n,\sigma}$ and $a_{\pp,\lambda,\sigma}$ are related by unitary transformations  as  
\begin{align}
	b_{\pp,n,\sigma}&=\sum_{\lambda=\pm}({\bm u}_{\pp,n,\sigma})_{\lambda}^* a_{\pp,\lambda,\sigma},\label{eq:b_to_a}\\ 
	a_{\pp,\lambda,\sigma}&=\sum_{n=1,2} ({\bm u}_{\pp,n,\sigma})_{\lambda} b_{\pp,n,\sigma}.\label{eq:a_to_b}
\end{align}
The results shown in Sec.~\ref{sec:IIB} are valid for $\bm{h}$ parallel to the $z$ direction.

\subsection{Interactions}
We now introduce electron-electron interactions to take into account electronic correlations that lead to superconductivity  discussed in Sec.~\ref{sec:finiteQ} and Sec.~\ref{sec:Results}. 
The interactions are taken as on-site Hubbard $U$ and the NN density-density interaction {$V$} within a chain, 
\begin{align}
\mathcal{H}_{\mathrm{int}}&= \frac{1}{N}
\sum_{\substack{\pp\pp'\qq \\ \lambda\sigma s}}
V^{\sigma s}(\pp,\pp')\,
a^{\dagger}_{\pp,\lambda,\sigma} a^{\dagger}_{\qq-\pp,\lambda,s}\,
a^{\phantom\dagger}_{\qq-\pp',\lambda,s} a^{\phantom\dagger}_{\pp',\lambda,\sigma},\label{eq:Hint}
\end{align}
with $N$ being the total number of unit cells.  
The coupling constant $V^{\sigma s}(\pp,\pp')$ is given as  
\begin{align}
\!\!\!V^{\sigma s}(\pp,\pp')&=\frac{U}{2}\delta_{\sigma\bar{s}}
+V \cos(p_z-p'_z)\nn
&=\begin{cases}
	\displaystyle{V(c_pc_{p'}+s_ps_{p'})\quad\quad\quad\ {\rm for\ }\sigma=s}\\[2mm]
	\displaystyle{\frac{U}{2}}+V(c_pc_{p'}+s_ps_{p'})\quad {\rm for\ }\sigma\ne s,	
\end{cases}
\end{align}
where $c_p=\cos p_z$ and $s_p=\sin p_z$. 
In this paper, we will take into account charge-charge interactions between the NN sites, while interactions in the spin sectors between the NN sites are not analyzed. This is because, in the present locally-noncentrosymmetric model, interesting superconducting properties such as finite-momentum Cooper pairs and triplet superconducting states can be realized solely by ``locally singlet'' pairs inside a single chain. 

In the band basis $b_{\kk,n,\sigma}$'s, Eq.~({\ref{eq:Hint}}) is written as 
\begin{align}
H_{\rm int}&=\frac{1}{N}\sum_{\substack{\pp\pp'\qq \\ mm' \sigma s}}
V_{\pp\pp'\qq mm'}^{\sigma s}
C_{\pp,\qq,m,\sigma s}^\dag
	C_{\pp',\qq,m',\sigma s}. \label{eq:Hint2}
\end{align}
Here, the $C$'s are the Cooper-pair operators given as  
\begin{align}
	C^\dag_{\pp,\qq,m,\sigma\sigma'} &= 
	b_{\pp,m,\sigma}^\dag b_{\qq-\pp,m,\sigma'}^\dag=-C^\dag_{\qq-\pp,\qq,m,\sigma'\sigma} , \label{eq:Crel}
\end{align}
The interaction coefficients in the band basis include the form factors due to Eq.~(\ref{eq:a_to_b}) and are given as 
\begin{align}
V_{\pp\pp'\qq mm'}^{\sigma s}=V^{\sigma s}(\pp,\pp')\sum_{\lambda=\pm}(U_{\pp,\qq,m}^{\sigma s})_\lambda^*
	(U_{\pp',\qq,m'}^{\sigma s})_\lambda.
	\label{eq:Vppqmm}
\end{align}
$U$'s are related to $\bm{u}$'s in Eqs.~(\ref{eq:b_to_a}) and (\ref{eq:a_to_b}) as 
\begin{align}
	(U_{\pp,\qq,m}^{\sigma\sigma'})_\lambda=({\bm u}_{\pp,m,\sigma})_{\lambda}	
	({\bm u}_{\qq-\pp,m,\sigma'})_{\lambda}
	=	(U_{\qq-\pp,\qq,m}^{\sigma'\sigma})_\lambda.
	\label{eq:Urel}
\end{align}

\subsection{Superconductivity}
In this subsection, we discuss superconductivity in the staggered chiral system where the Hamiltonian is given by {Eqs.~(\ref{eq:H3d}) and (\ref{eq:Hint}).} We first analyze what types of zero-momentum Cooper pairs are favored by our interactions in Eq.~(\ref{eq:Hint}). Then, we  introduce the gap equations for finite-momentum (finite-$\qq$) Cooper pairs e.g., Fulde-Ferrell (FF) \cite{FuldeFerrell1964} and Larkin-Ovchinnikov (LO) \cite{LarkinOvchinnikov1965} states. Parity-mixing terms for the finite-$\qq$ Cooper pairs are discussed for simple cases.  Throughout this subsection, we assume the magnetic field is parallel to the $z$ direction. See Appendix \ref{app:C} for in-plane magnetic field. 

\subsubsection{Attractive interactions}
{The pairing interactions} can be analyzed by transforming
 the interactions (\ref{eq:Hint2}) into spin-singlet and triplet sectors. Here we discuss zero-momentum Cooper pairs. 
 Since there is no spin SU(2) symmetry in the presence of the Ising-type SOI, the triplet pair with the $z$ component of the total spin $S_z=0$ is not degenerate with those for $S_z=\pm 1$. 
 We also note that due to the sublattice degrees of freedom (i.e., ``alternating'' chains), there appear additional momentum dependent factors ($U$'s) in addition to those arising from the intersite interactions $V$. 

Let us first decompose $H_{\rm int}$ as $H_{\rm int}=H_{{\rm int}}^{s=}+H_{{\rm int}}^{t=}+H_{{\rm int}}^{s\ne}+H_{{\rm int}}^{t\ne}$, where $H_{\rm int}^{s,t =} (H_{\rm int}^{s,t \ne})$ is the interaction between intra-band (inter-band) Cooper pairs and $s (t)$ represents spin-singlet (spin-triplet) channel. From Eq.~(\ref{eq:Hint2}) with $m=m'$ and $\qq=\bm{0}$, we obtain
\begin{align}
H_{{\rm int}}^{s=}=&\frac{1}{2N}\sum_{\pp\pp',m}\left[V(c_p c_{p'}+s_ps_{p'}\eta_\pp\eta_{\pp'})+\frac{U}{2}\right]
	\nn
&\times\frac{1}{2}\Big(C_{\pp m,\up \dw}^\dag-C_{\pp m,\dw \up}^\dag\Big)\Big( C_{\pp',m,\up \dw}-C_{\pp',m,\dw \up}\Big),\label{eq:Hint_sin}\\
H_{{\rm int}}^{t=}=&\frac{1}{2N}\sum_{\pp\pp',m}\Bigg\{\left[V(s_ps_{p'}+c_pc_{p'}\eta_\pp\eta_{\pp'})+\frac{U}{2}\eta_\pp\eta_{\pp'}\right]\nn
&\times\frac{1}{2}\Big(C_{\pp m,\up \dw}^\dag+C_{\pp m,\dw \up}^\dag\Big)\Big( C_{\pp',m,\up \dw}+C_{\pp',m,\dw \up}\Big)\nn
+&Vs_ps_{p'}
	\sqrt{(1-\eta_\pp^2)(1-\eta_{\pp'}^2)}
	\sum_{\sigma}C_{\pp,m,\sigma\sigma}^\dag
	C_{\pp',m,\sigma\sigma}\Bigg\}\label{eq:Hint_tri}.
\end{align}
Here, $C_{\pp'm,\sigma\sigma'}\equiv C_{\pp'\!,\bm{0},m,\sigma\sigma'}$ and we have used the expressions for $U$'s listed in Table~\ref{tbl:form} and the factor $\eta_\pp$ is defined by 
\begin{equation}
\eta_\pp = \frac{g \sin p_z}{\sqrt{T_\pp^2 + \left(g\sin p_z\right)^2}}.\label{eq:eta}
\end{equation}

\begin{table}[bt]
  \caption{List of the form factors $(U_{\pp,\qq={\bf{0}},m}^{\sigma s})_{\lambda}$. $\eta_\pp$ is given by Eq.~(\ref{eq:eta}).   }
  \centering
  \begin{tabular}{cc}
  \hline\hline
	form factor & \hspace{0.7cm}expression \hspace{0.7cm} \\
  \hline\\[-3mm]
  $(U_{\pp,m}^{\up \up })_\lambda$, $(U_{\pp,m}^{\dw\dw})_\lambda$ & $\displaystyle{\tfrac{1}{2}\sqrt{1-\eta_\pp^2}}$ \\[2mm]
  $(U_{\pp,1}^{\up \dw})_+$, $(U_{\pp,2}^{\dw \up})_+$,   $(U_{\pp,1}^{\dw \up})_-$, $(U_{\pp,2}^{\up \dw})_-$  & $\displaystyle{\tfrac{1}{2}(1+\eta_\pp)}$\\[2mm]
$(U_{\pp,1}^{\up \dw})_-$, $(U_{\pp,2}^{\dw \up})_-$,  $(U_{\pp,1}^{\dw \up})_+$, $(U_{\pp,2}^{\up \dw})_+$ & $\displaystyle{\tfrac{1}{2}(1-\eta_\pp)}$\\[2mm]
\hline\hline
  \end{tabular}
  \label{tbl:form}
\end{table}
When only one band crosses the Fermi level, it is sufficient to consider only intra-band terms. Thus, one can read the leading spin--orbital basis functions from Eqs.~(\ref{eq:Hint_sin}) and (\ref{eq:Hint_tri}) as 
\begin{align}
&\text{singlet ($S_z=0$):} && \{1,\ \cos p_z,\ \eta_\pp \sin p_z\},\nonumber\\[2mm]
&\text{triplet }(S_z=0): && \{\sin p_z,\ \eta_\pp,\ \eta_\pp \cos p_z\},\nn
&\text{triplet }(S_z=\pm1): && \sqrt{1-\eta_\pp^2}\,\sin p_z.\label{eq:basis}
\end{align}
Note that {the} $\eta_\pp$ basis function appears in the $S_z=0$ triplet sector even in the absence of 
the intersite interaction $V$, as it arises from the onsite interaction $U$ projected onto the band basis~\cite{Nomoto2016}.  

For completeness, we list the inter-band interactions $H_{{\rm int}}^{s\ne}+H_{{\rm int}}^{t\ne}$, where 
\begin{align}
	H^{s\ne }_{\rm int}=&\frac{1}{2N}\sum_{\pp\pp',m\ne n}\left[V(c _pc_{p'}-s_ps_{p'}\eta_\pp\eta_{\pp'})+\frac{U}{2}\right]\nn
	&\times \frac{1}{2}\Big(C_{\pp m,\up \dw}^\dag-C_{\pp m,\dw \up}^\dag\Big)\Big( C_{\pp',n,\up \dw}-C_{\pp',n,\dw \up}\Big),\\
	H^{t\ne }_{\rm int}=&\frac{1}{2N}\sum_{\pp\pp',m\ne n}\Bigg\{\left[V(s_ps_{p'}-c _pc_{p'}\eta_\pp\eta_{\pp'})-\frac{U}{2}\eta_\pp\eta_{\pp'}\right]\nn
	&\times \frac{1}{2}\Big(C_{\pp m,\up \dw}^\dag+C_{\pp m,\dw \up}^\dag\Big)\Big( C_{\pp',n,\up \dw}+C_{\pp',n,\dw \up}\Big)\nn
	+&Vs_ps_{p'}\sqrt{(1-\eta_\pp^2)(1-\eta_{\pp'}^2)}\sum_{\sigma}
	C_{\pp,m,\sigma\sigma}^\dag
	C_{\pp',n,\sigma\sigma} \Bigg\}.
\end{align}
These inter-band couplings become important when multiple bands cross the Fermi level, while we will not discuss such situation in this paper for simplicity.

\subsubsection{Superconductivity with a finite momentum} \label{sec:finiteQ}

The superconducting transition temperature $T_c$ is determined from the
linearized self-consistent gap equations within the weak coupling BCS approximation. Here, we consider the cases where the magnetic field $\bm{h}$ is along the $z$ direction $(\bm{h}\parallel\bm{c})$. Thus, the $z$ component of the spin is a good quantum number and the gap equation is simpler than the cases for $\bm{h}\perp \bm{c}$.  The expressions for $\bm{h}\perp \bm{c}$ are summarized in Appendix~\ref{app:C}.

To simplify the gap equations it is useful to introduce symmetrized interaction and we rewrite Eq.~(\ref{eq:Hint2}) as 
\begin{align}
&H_{\rm int}=\frac{1}{N}\!\!\!\!\!\sum_{\substack{\pp\pp'\qq \\ mm' \sigma\sigma'ss'}}\!\!\!\!\!
V_{\pp\pp'\qq mm'}^{\sigma\sigma'ss'}
C_{\pp,\qq,m,\sigma s}^\dag
	C_{\pp',\qq,m',\sigma's'},\\
&V^{\sigma\sigma's s'}_{\pp,\kk,\qq,mn}\equiv V^{\sigma s}_{\pp,\kk,\qq,mn}\delta_{\sigma\sigma'}\delta_{ss'}. 
\end{align}
Although it is difficult to derive a simple expression owing to finite $\qq$ in $U$'s, $H_{\rm int}$ is written as 
\begin{align}
	H_{\rm int}=&\frac{1}{N}\sum_{\pp\pp'\qq}\sum_{m,m'}\sum_{\sigma,\lambda}
	\left[\frac{U}{2}+V(c_pc_{p'}+s_ps_{p'})\right]\nn
	&\times(U_{\pp,\qq,m}^{\sigma\bar{\sigma}})_\lambda^{*}
	(U_{\pp',\qq,m'}^{\sigma\bar{\sigma}})_\lambda
	C_{\pp\qq,m,\sigma\bar{\sigma}}^\dag
	C_{\pp'\qq,m',\sigma\bar{\sigma}}	\nn
	+&\frac{1}{N}\sum_{\pp\pp'\qq}\sum_{m,m'}\sum_{\sigma,\lambda}V(c_pc_{p'}+s_ps_{p'})\nn
	&\times (U_{\pp,\qq,m}^{\sigma\sigma})_\lambda^{*}
	(U_{\pp',\qq,m'}^{\sigma\sigma})_\lambda
	C_{\pp\qq,m,\sigma\sigma}^\dag
	C_{\pp'\qq,m',\sigma\sigma}.\label{eq:Hfinite-q-intra2}
\end{align}
For small but finite $\qq$ (particularly $\qq\parallel \hat z$) parity mixing terms proportional to $\qq$ appear. Let us focus on the first term in Eq.~(\ref{eq:Hfinite-q-intra2}), since only the
opposite-spin sector can generate the singlet--triplet mixing discussed below. 
For small $\qq$, it is sufficient to keep the linear-order term as 
\begin{align}
	(U_{\pp,\qq,m}^{\sigma\bar{\sigma}})_\lambda 
	&\simeq (U_{\pp,m}^{\sigma\bar{\sigma}})_\lambda +\qq\cdot (\bm{U}_{\pp,m}^{\prime\sigma\bar{\sigma}})_\lambda,\nn
	(\bm{U}_{\pp,m}^{\prime\sigma\bar{\sigma}})_\lambda&\equiv \left[\frac{\partial}{\partial \kk}({\bm u}_{\kk,m,\bar{\sigma}})_{\lambda}\right]_{\kk=-\pp}({\bm u}_{\pp,m,\sigma})_{\lambda}.
\end{align}
It is noted that $\qq$ dependence does not appear from $\theta_{\qq-\pp}$ and $\theta_{\qq-\pp'}$ defined in Eq.~\eqref{eq:Hkparallel} since 
\begin{align}
	&(U_{\pp,\qq,m}^{\sigma\bar{\sigma}})^*_\lambda(U_{\pp',\qq,m}^{\sigma\bar{\sigma}})_\lambda\nn
	&=({\bm u}_{\pp,m,\sigma})^*_{\lambda}	
	({\bm u}_{\pp',m,\sigma})_{\lambda}	
	({\bm u}_{\qq-\pp,m,\bar{\sigma}})^*_{\lambda}({\bm u}_{\qq-\pp',m,\bar{\sigma}})_{\lambda},
\end{align}
which means that the $\qq$ dependent parts in $\theta_{\qq-\pp}$ and $\theta_{\qq-\pp'}$ cancel out. Here, we consider the $m=m'$ case for simplicity. The results after the  $\lambda$ summation in Eq.~\eqref{eq:Hfinite-q-intra2}
 are 
\begin{align}
	\sum_{\lambda=\pm}(U_{\pp,\qq,m}^{\sigma\bar{\sigma}})^*_\lambda(U_{\pp',\qq,m}^{\sigma\bar{\sigma}})_\lambda & {\simeq
	\sum_{\lambda=\pm}(U_{\pp,m}^{\sigma\bar{\sigma}})^*_\lambda (U_{\pp',m}^{\sigma\bar{\sigma}})_\lambda} \nn
	&-\frac{1}{{4}} \qq\cdot (\bm{\rho}_\pp \eta_{\pp'}+\eta_{\pp}\bm{\rho}_{\pp'}), \label{eq:mixing_term}
\end{align} 
where $\bm{\rho}_\pp$ is given by
\begin{align}
	\bm{\rho}_{\pp}\equiv \frac{\partial}{\partial \pp}\eta_\pp=\bm{\rho}_{-\pp}.
\end{align}
This term generates the mixing between the spin triplet and singlet Cooper pairs with $S_z=0$.

We show the linearized SC gap equations \cite{NakamuraYanase2017} for finite-$\qq$ momentum Cooper pairs in our model.  
Ignoring interband pairs, the finite-$\qq$ linearized gap equation for the band $m,n=1,2$ reads, 
\begin{align}
&\Delta^{\sigma s}_{\pp \qq m} 
= 
\frac{1}{N}
\sum_{\kk\sigma's'n}\bigl[V^{s\sigma'\sigma s'}_{\qq-\pp,\kk,\qq,mn}
- V^{\sigma\sigma'ss'}_{\pp,\kk,\qq,mn}\bigr]\,
\mathcal{T}_{\kk\qq n}^{\sigma's'}\,\Delta^{\sigma's'}_{\kk\qq n},\label{eq:gap}
\end{align}
where  
\begin{align}
\mathcal{T}_{\kk\qq n}^{\sigma s}
\equiv \frac{\tanh(\beta\xi^\parallel_{\kk,n,\sigma}/2)+\tanh(\beta\xi^\parallel_{\qq-\kk\,n,s}/2)}
{2(\xi^\parallel_{\qq-\kk\, n, s}+\xi^\parallel_{\kk,n,\sigma})}.
\end{align}
Here, $\beta=1/T$ is the inverse temperature ($T$) with setting the Boltzmann constant to unity.

\section{Results} \label{sec:Results}

In this section, we discuss the temperature--magnetic-field phase diagrams,
restricting our attention to superconductivity and neglecting competing
symmetry-broken phases. Although competition with other ordered states may be important in
specific materials, here we focus on the intrinsic superconducting
instabilities associated with alternating chirality. The superconducting transition temperature $T_c$ is determined by the highest temperature at which the gap equation is satisfied among $\qq={\bf 0}$ and finite $\qq$'s.

Throughout this section, we consider a simple situation in which only one band crosses the Fermi level. We solve the gap equation (\ref{eq:gap}) [Eq.~(\ref{eq:gapEq2}) for $\bm{h}\perp  \bm{c}$ ] numerically on finite-size wavenumber mesh ($\kk$-mesh). Since the system considered is quasi-one dimensional, we take asymmetric $\kk$-mesh with a finer grid $N_z$ for $k_z$, while set smaller grids $N_X=N_Y$ for {$k_X=\kk\cdot \bm{X}$ and $k_Y=\kk\cdot \bm{Y}$}. Typically, we set 
$N_X\times N_Y\times N_z=8\!\times\!8\!\times\!128$ to $16\!\times\!16\!\times\!256$ for representative parameters $t_x=0.3$, $t_y=0.2$, $t_z\!=\!1$, $g=0.4$, and $\mu=-2.1$. See $\kk$-mesh dependence of phase diagram in Appendix~\ref{app:FS}. {We treat $U$ and $V$ as phenomenological attractive interactions and
focus on the weak-coupling superconducting instability.} A treatment of properties deep inside the superconducting state
\cite{Shimahara1998PhaseFluctuations,NunchotYanase2024} and of fluctuations near finite-$\qq$ instabilities \cite{DalidovichYang2004,Ishizuka2018}
requires substantially more demanding numerical calculations, particularly for finite-$\qq$ states, and is beyond the scope of this work.

\subsection{Phase diagrams}

\begin{figure}[h!]
\begin{center}
\includegraphics[width=0.5\textwidth]{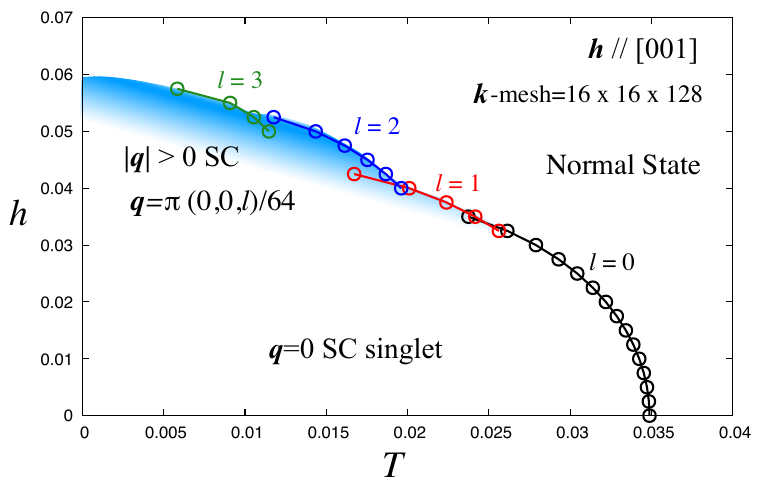}
\end{center}

\caption{$T$--$\bm{h}$ phase diagram for $\bm{h}\parallel[001]$ highlighting the stabilization of finite-$\qq$ pairing with $\qq\parallel\bm{c}$ by the quasi-one-dimensional Fermi-surface geometry. $t_x=0.3$, $t_y=0.2$, $g=0.4$, $\mu=-2.1$, $U=-1.06$, and $V=-0.3$.}
\label{fig:5}
\end{figure}

We first discuss the $T$--$\bm{h}$ phase diagram for $\bm{h} \parallel \bm{c}$. 
For $U<0$, it is natural to expect realization of local spin-singlet Cooper pairs inside each chain. These singlet pairs are subject to Pauli pair breaking for
$\bm h\parallel\bm c$. At sufficiently high fields, finite-$\qq$ pairing
partially compensates the mismatch between the opposite-spin Fermi points. Figure~\ref{fig:5} shows the resulting $T$--$\bm h$ phase diagram. For low magnetic fields, spin-singlet superconductivity with $\qq=\bf{0}$ is realized. As $h$ increases, this $\qq=\bf{0}$ superconductivity becomes unstable and is replaced by finite-$\qq$ superconductivity with $S_z=0$ and $\qq \parallel \bm{c}$ above $h\simeq 0.035$. The value of $|\qq|$ increases as $h$ increases. In actual numerical calculations, due to the finite $\bm{k}$-mesh, the value of $\bm{q}$ is discretized and $\bm{q}=\frac{\pi}{64}(0,0,l)$ in Fig.~\ref{fig:5}. This behavior is naturally understood from pairing between
opposite-spin states on the Zeeman-split FSs, as illustrated in Fig.~\ref{fig:2}(b). {We emphasize that the finite-$\qq$ instability itself is not specific
to staggered chirality; its primary origin is the Zeeman-induced
mismatch of the quasi-one-dimensional Fermi surfaces. The staggered SOI
instead generates the finite-$\qq$ singlet--triplet mixing described by
Eq.~\eqref{eq:mixing_term}. By contrast, the chain-odd PDW state discussed below for transverse fields relies
directly on the staggered SOI.}

Next, we discuss the superconducting phase diagram for $\bm{h} \perp \bm{c}$. Since our model ignores the in-plane anisotropy in the spin sector, the direction of $\bm{h}$ inside the $xy$ plane does not alter the results. Thus, we fix the field direction along the $x$ direction for simplicity. 

\begin{figure}[h!]
\begin{center}
\includegraphics[width=0.49\textwidth]{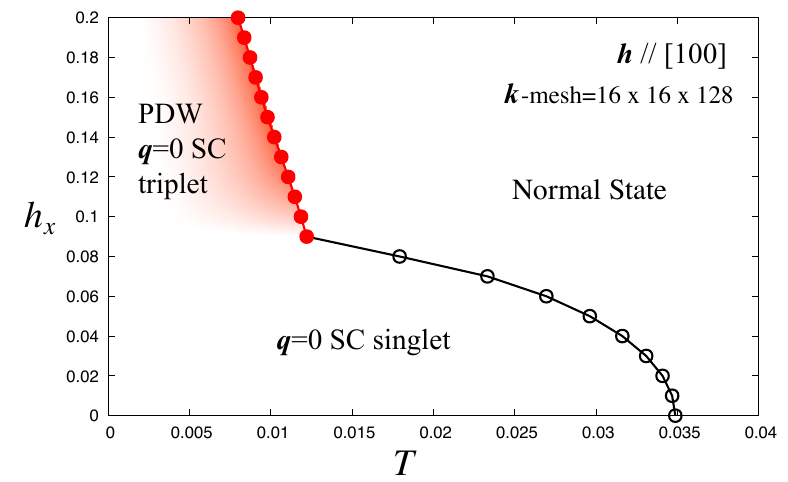}
\end{center}

\caption{$T$--$\bm{h}$ phase diagram for $\bm{h}\parallel[100]$, showing {the leading superconducting instabilities from the normal state upon lowering temperature: a $\qq=0$ singlet instability at low fields and a chain-odd PDW instability with dominant $S_z=0$ character at higher fields.} Parameters: $t_x=0.3$, $t_y=0.2$, $g=0.4$, $\mu=-2.1$, $U=-1.06$, and $V=-0.3$.}
\label{fig:6}
\end{figure}

Figure \ref{fig:6} shows $T$--$\bm{h}$ phase diagram for $\bm{h}\parallel \bm{a}$. Similarly to the cases for $\bm{h} \parallel \bm{c}$, spin-singlet superconductivity with $\qq=\bf{0}$ is stable for  low magnetic fields. In contrast, a triplet superconducting state with {dominant} $S_z=0$ {character} emerges in the high-field,
low-temperature region. This chain-odd superconducting state is analogous to the PDW state
discussed in locally noncentrosymmetric multilayer systems
\cite{Yoshida2012,WatanabeYoshidaYanase2015,NakamuraYanase2017}. 
{
Here, following the terminology used for locally noncentrosymmetric multilayer systems, we call this $\qq={\bf 0}$, chain-odd state a PDW state; the modulation occurs within the unit cell rather than through translational-symmetry breaking.} The stabilization of this state under an in-plane field is natural
because the $S_z=0$ triplet state corresponds to an equal-spin
combination in the field-quantization basis and is therefore less
susceptible to Pauli depairing than the singlet state. {This reduced transverse Pauli depairing can also be viewed as an
Ising-protection effect associated with the staggered Ising SOI, as
discussed in Sec.~\ref{sec:DiscussionA}.} Note that the local attractive interaction $U<0$ leads to attraction also in triplet channel as $\sim \frac{U}{2}\eta_\pp\eta_{\pp'}$ in \eqref{eq:Hint_tri}. The presence of 
SOI is also important as reflected in the Bloch band eigenvector, where the band mixing terms are proportional to $h_x\eta_{\pp}$ in Eqs.~(\ref{eq:Beigen1})--(\ref{eq:Beigen4}). 

The PDW instability persists beyond the field range shown in Fig.~6. At higher fields, however, the second band starts to contribute appreciably near the Fermi level, and the single-band treatment used here must be replaced by a full multiband gap equation. In addition, orbital pair breaking, neglected in the present Pauli-limited model, is expected to become increasingly relevant at such high fields. We therefore restrict Fig.~6 to the field range necessary to demonstrate the transition from the low-field singlet state to the PDW state.

\subsection{Gap functions}

Superconducting gap functions at the transition temperature are obtained by solving Eq.~\eqref{eq:gap}. In this paper, the lower band with $n=1$ has the FS. Thus, $\Delta_{\kk\qq 1}^{\sigma\sigma'}$ is finite and $\Delta_{\kk\qq 2}^{\sigma\sigma'}=0$ in the weak-coupling approximation. In addition, there are no equal-spin pairing states in the phase diagrams shown in Figs.~\ref{fig:5} and \ref{fig:6}. Therefore, we concentrate on $\Delta_{\kk\qq 1}^{\uparrow\downarrow}$ and $\Delta_{\kk\qq 1}^{\downarrow\uparrow}$. 

\begin{figure}[t]
\begin{center}
\includegraphics[width=0.49\textwidth]{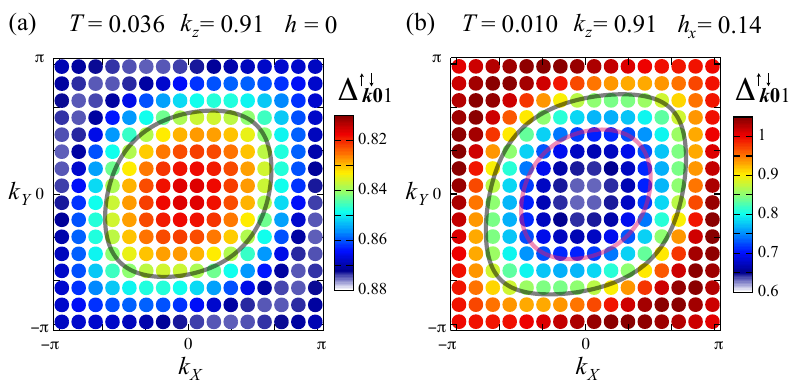}
\end{center}

\caption{Superconducting gap function $\Delta^{\uparrow\downarrow}_{\kk {\bf 0}1}$ in $k_{X}$--$k_{Y}$ plane for $k_z=0.91$ at the superconducting transition. (a) $\qq={\bf 0}$ singlet state with $\Delta^{\uparrow\downarrow}_{\kk {\bf 0}1}=-\Delta^{\downarrow\uparrow}_{\kk {\bf 0}1}$ for $\bm{h}={\bf 0}$ and $T=0.036$ and (b) PDW ($\qq={\bf 0}$ $S_z=0$ triplet) state with $\Delta^{\uparrow\downarrow}_{\kk {\bf 0}1}=+\Delta^{\downarrow\uparrow}_{\kk {\bf 0}1}$ for $\bm{h}=(h_x,0,0)$ with $h_x=0.14$ and $T=0.010$. Parameters are the same as used in Figs.~\ref{fig:5} and \ref{fig:6}. The normalization is $(N_XN_YN_z)^{-1}\sum_{\kk,\sigma\sigma'}|\Delta^{\sigma\sigma'}_{\kk {\bf 0}1}|^2=1$, where $\Delta^{\sigma\sigma}_{\kk {\bf 0}1}=0$ and {a real gauge is chosen for the gap function}. The lines indicate the FS cross sections at $k_z=0.91$.}
\label{fig:7}
\end{figure}

Let us first show the conventional $\qq=0$ pairing state. Figure \ref{fig:7}(a)  shows superconducting gap function $\Delta_{\kk{\bf{0}}1}^{\uparrow\downarrow}=-\Delta_{\kk{\bf{0}}1}^{\downarrow\uparrow}$ for $\bm{h}=\bf{0}$ and $T\simeq 0.036$ in $k_X$--$k_Y$ plane with $k_z\simeq 0.91$. This corresponds to the $\qq={\bf 0}$ SC singlet in Fig.~\ref{fig:5}. This is simply realized when singlet Cooper pairs mediated by the large attractive force $U<0$ are formed in each chain with the same phase. The line is the FS cut on the $k_z\simeq 0.91$ plane, where the amplitude of $\Delta^{\uparrow\downarrow}_{\kk {\bf 0} 1}$ is approximately constant. There {is a}  small $k_{X,Y}$ dependence due to the three-dimensional hoppings in the model, but the variation is within 10\%. This suggests that the quasi-one-dimensional  electronic states are important in the staggered chain model. Figure \ref{fig:7}(b) shows superconducting gap function for the PDW state in Fig.~\ref{fig:6} for large $\bm{h}=(h_x,0,0)$ with $h_x=0.14$, where the leading instability occurs in $S_z=0$ triplet sector with $\Delta_{\kk\bm{0} 1}^{\uparrow\downarrow}=\Delta_{\kk\bm{0} 1}^{\downarrow\uparrow}$. Since this Cooper pair is an equal-spin pair along the transverse magnetic field \cite{Suzuki2020}: ``$\to\to-\leftarrow\leftarrow$'', {the Pauli depairing effect is strongly suppressed}.

\begin{figure}[t]
\begin{center}
\includegraphics[width=0.45\textwidth]{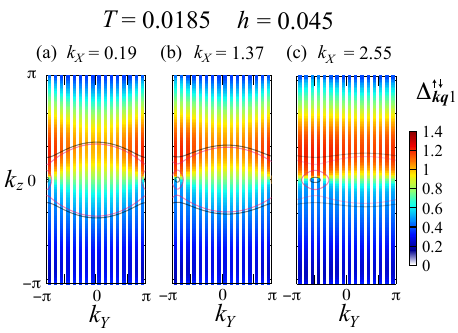}
\end{center}

\caption{$\Delta^{\uparrow\downarrow}_{\kk\qq 1}$ as a function of $k_Y$ and $k_z$ with fixed $k_X$ for $h=0.045$. (a) $k_X=0.19$, (b) $k_X=1.37$, and (c) $k_X=2.55$. Parameters are the same as used in Figs.~\ref{fig:5} and \ref{fig:6}. The normalization is $(N_XN_YN_z)^{-1}\sum_{\kk,\sigma\sigma'}|\Delta^{\sigma\sigma'}_{\kk {\bm q}1}|^2=1$, where $\Delta^{\sigma\sigma}_{\kk {\bm q}1}=0$. The lines indicate the FS cross sections.}
\label{fig:8}
\end{figure}

For finite-$\qq$ SC appearing for large $\bm{h}=(0,0,h)$ in Fig.~\ref{fig:5}, the superconducting gap function consists of both singlet and triplet components. As discussed in Sec.~\ref{sec:finiteQ}, this hybridization is approximately given by {$\eta_\kk \boldsymbol{\rho_\kk}\cdot \qq$} for small $|\qq|$. To illustrate these effects, 
we plot $\Delta^{\uparrow\downarrow}_{\kk\qq 1}$ in Fig.~\ref{fig:8} as a function of $k_Y$ and $k_z$ with fixed $k_X$ for $h=0.045$, where $l=2$ finite-$\qq$ SC is realized below $T\simeq 0.0185$. Note that the fermion antisymmetry leads to $\Delta^{\uparrow\downarrow}_{\kk\qq 1}=-\Delta^{\downarrow\uparrow}_{-\kk+\qq \qq 1}$. {A real gauge is chosen for the gap function, and the color represents
$\Delta^{\uparrow\downarrow}_{\kk\qq1}$}.  
For the three cases (a) $k_X=0.19$, (b) 1.37, and (c) 2.55, the overall profiles of $\Delta^{\uparrow\downarrow}_{\kk\qq 1}$ are similar and are approximately described by  $\sim$ const.$+\sin k_z$. See the discussion in Sec.~\ref{sec:finiteQ}. These observations confirm the mixing between the spin singlet and triplet Cooper pairs. The gap amplitude is large in the $k_z>0$ region near the main FSs.
 For (a) and (b), the colormap with large amplitude in red follows the dispersive main FSs along $k_Y$. In contrast, the nearly flat FS in panel (c) leads to only weak $k_Y$ dependence of $\Delta^{\uparrow\downarrow}_{\kk\qq 1}$.
 Near the small FSs around $k_z=0$ and $k_Y\sim -\pi$,  $\Delta^{\uparrow\downarrow}_{\kk\qq 1}$ also shows a fine structure 
 despite the smaller values of $N_X$ and $N_Y$ compared with $N_z$. For the order parameter realized below the SC transition temperature, 
 the present linearized analysis cannot determine which combination of
the $+\qq$ and $-\qq$ components is realized below $T_c$, e.g., an FF,
LO, or intermediate complex-stripe state \cite{Sumita2025}.

\section{Discussion}\label{sec:Discussion}
We have demonstrated L-NCS superconductivity in a $D_2$ staggered
chiral-chain system. Finite-momentum superconductivity emerges for fields
parallel to the chains [Fig.~\ref{fig:5}], whereas an $S_z=0$ triplet PDW
state is stabilized for transverse fields [Fig.~\ref{fig:6}].
In this section, we first discuss the similarities and differences between
our system and previously studied L-NCS Rashba systems. We then classify
crystallographic settings that can host staggered chiral chains, with the
aim of guiding future materials searches.

\subsection{{Comparison with other locally noncentrosymmetric systems}}\label{sec:DiscussionA}
{As demonstrated in Sec.~\ref{sec:Results}, the present system shows
$T$--${\bm h}$ phase diagrams similar to those in L-NCSs such as bilayer
and multilayer Rashba systems
\cite{FischerLoderSigrist2011,Maruyama2012,Yoshida2012,
NakamuraYanase2017,FischerSigristAgterbergYanase2023}.
In previous studies of such systems, various types of SC have been proposed
under magnetic fields, including finite-$\qq$ helical and stripe states
\cite{Kaur2005,AgterbergKaur2007} and layer-odd PDW states
\cite{Yoshida2012,NakamuraYanase2017}. From the viewpoint of the spin structure, however, the present
Ising-type SOI is more closely related to locally noncentrosymmetric systems with staggered Ising 
{SOI}, such as
bilayer transition-metal dichalcogenides
\cite{NakamuraYanase2017}.
The local attraction favors spin-singlet pairing on each chain, while
the staggered SOI and the magnetic field stabilize a chain-odd combination
in which the pair amplitudes on the two inversion-related chains have
opposite signs
\cite{Maruyama2012,Yoshida2012,WatanabeYoshidaYanase2015,
NakamuraYanase2017}.} Opposite signs of the $s$-wave pair amplitudes on the two
inversion-related chains result in an odd-parity triplet state in the band basis  \cite{Yoshida2012,NakamuraYanase2017}. The interaction \eqref{eq:Hint_tri} manifests this in the term $U\eta_{\pp}\eta_{\pp'}$ for the $S_z=0$ sector, where $\eta_\pp\sim g\sin p_z$ as given in Eq.~\eqref{eq:eta}. 
The absence of a corresponding local attractive term in the ESP sector
helps explain the strong field-direction anisotropy: the PDW state is
stabilized for $\bm h\parallel[100]$ but not for $\bm h\parallel[001]$.

{The robustness of the low-field \(q=0\) \(s\)-wave singlet state against a transverse magnetic field can be understood in terms of Ising protection. Although the full system preserves inversion symmetry and the bands remain doubly degenerate at zero field, the staggered Ising SOI produces opposite hidden spin polarizations on the two inversion-related chains. As seen from Eq.~(B2), the magnitude of the intraband matrix element of a transverse Zeeman field is reduced as
\begin{align}
\left|h_x^{\mathrm{eff}}(\pp)\right|
=
\frac{|T_{\pp}|}{\sqrt{T_{\pp}^2+G_{\pp}^2}}|h_x|.	
\end{align}
Thus, when the staggered Ising SOI dominates over the interchain hybridization, \( |G_{\pp}|\gg |T_{\pp}| \), Pauli depairing of the low-field \(s\)-wave state by a transverse field is strongly suppressed. From the local noncentrosymmetric viewpoint, this protection can also be understood in terms of \(d_z\)-type triplet pair correlations admixed into the predominantly singlet state by the local Ising SOI, with opposite signs on the two inversion-related chains. These induced triplet correlations are therefore staggered and compatible with the global inversion symmetry of the system. At higher transverse fields, the system instead undergoes the transition to the chain-odd PDW state discussed above.
}

Another similarity is the presence of finite-$\qq$ SC under magnetic fields. Several ordered states can emerge below $T_c$ once a finite pairing momentum is favored. The simplest candidates are the FF and LO states \cite{FuldeFerrell1964,LarkinOvchinnikov1965}, while more general superpositions of the $+\qq$ and $-\qq$ components, including complex-stripe states, have also been discussed \cite{YoshidaSigristYanase2013}. For systems with higher rotational symmetry, multi-$\qq$ states involving symmetry-related pairing momenta have also been investigated \cite{Shimahara1998multi,DaidoYanaseLaw2025}. Our quasi-one-dimensional dispersion [Fig.~\ref{fig:4}] strongly reduces the number of symmetry-related finite-$\qq$ minima, leaving primarily the competition among different combinations of the symmetry-related $+\qq$ and $-\qq$ components.

For $\bm h\parallel [001]$, the Zeeman field produces a mismatch between
the opposite-spin Fermi points.  The quasi-one-dimensional FS makes a momentum shift along the chain direction particularly effective
in recovering the Cooper-pair phase space, leading to a finite
$\qq\parallel\bm c$ instability
\cite{FuldeFerrell1964,LarkinOvchinnikov1965}. 
Once $\qq$ becomes finite, the staggered SOI generates the linear-in-$q$
singlet--triplet mixing described by Eq.~\eqref{eq:mixing_term}.

A limitation of the present analysis is that 
the linearized gap equation \eqref{eq:gap} determines the leading pairing momentum and the gap symmetry at $T_c$, but does not determine the actual linear combination of the $+\qq$ and $-\qq$ components below $T_c$.
Distinguishing an FF state from an LO or more general stripe state requires a nonlinear Ginzburg--Landau analysis including quartic terms
or a self-consistent Bogoliubov--de Gennes calculation \cite{Sumita2025,NunchotYanase2024}. Fluctuations are known to  further modify the stability of finite-momentum
superconductivity
\cite{Shimahara1998PhaseFluctuations,DalidovichYang2004,
Agterberg2020PDWReview}. Analyzing these effects is an important direction for future work.

\subsection{Crystallographic settings for staggered chiral chains}
In this paper, we have demonstrated that L-NCS superconductivity can emerge in
staggered chiral-chain systems using a minimal $D_2$ chain model. {T}here are various systems consisting of such staggered chiral chains. It is beyond the scope of the present study to analyze them case by case since they share the common physics arising from the staggered chirality presented in this study.
To guide future materials searches, it is important to classify which space groups correspond to our setting with staggered chiral chains. Thus, to close our discussion, we present candidate space groups $\mathcal G$ and Wyckoff positions in the monoclinic, orthorhombic, tetragonal, trigonal, and hexagonal crystal {systems} considered here. The crystallographic information on space groups, Wyckoff positions, site symmetries, and symmetry operations is taken from
International Tables for Crystallography, Vol.~A \cite{InternationalTablesA2005}. We select the candidate $\mathcal G$ in Tables \ref{table:tbl3}, \ref{table:tbl1}, and \ref{table:tbl2} as follows.

First, we select centrosymmetric space groups belonging to the relevant
monoclinic, orthorhombic, tetragonal, trigonal, and hexagonal crystal systems.
The corresponding crystal point groups considered here are
${\mathcal G}_L=C_{2h}$, $D_{2h}$, $C_{4h}$, $D_{4h}$, $C_{3i}$, $D_{3d}$, $C_{6h}$, and $D_{6h}$. Here, we have excluded cubic groups, since we consider systems with chiral chains along one direction. For tetragonal and hexagonal systems, we assume that chains are along the $c$ direction and find no candidates in {$C_{6h}$} and $D_{6h}$ {point groups} due to the presence of horizontal mirror symmetry. 
{
In these hexagonal space groups, the horizontal mirror operation maps each chain onto itself, thereby prohibiting a uniform chirality along the chain.
}

Second, we identify the Wyckoff positions whose local point group $\mathcal G_{\rm loc}$ belongs to chiral point groups, i.e., $D_n$ and $C_n$ ($n=2,3,4,6$), where $n=1$ is omitted unless no special Wyckoff position with a
nontrivial chiral site symmetry exists, in which case the general
position is retained as the only candidate. This is also related to the reason why we have not included ${\mathcal G}_L=C_i$ above. It is noted that a chiral local site symmetry allows a finite $G_0$, but the magnitude and microscopic realization depend on the local orbital and cluster structure
\cite{HayamiYatsushiroYanagiKusunose2018,
KusunoseOiwaHayami2020,Matsubara2026}. {For the polar chiral site symmetries $C_n$, additional polar
multipoles and associated SOI components are in general symmetry
allowed, whereas the $D_n$ sites provide a cleaner realization of
chirality-induced SOI.}

 Third, we locate the position of inversion centers. From this, one can also find a pair of sites with opposite chirality. 
 Finally, we require the absence of mirror or glide operations that reverse the chirality within a given chain.
  Here, we assume that the chains run along crystallographic axes. This does not mean there are no improper operations in $\mathcal G$. The improper operations such as the space inversion change the chirality and simultaneously exchange the positions in a staggered pair. When a set of atoms belonging to a Wyckoff position can be regarded as a cluster and they form cluster chains, one needs to further consider the symmetry of cluster. For example, in the model consisting of distorted tetrahedra in Fig.~\ref{fig:1}(b), the cluster symmetry is $D_2$. In this case one can construct an effective  chiral-chain model based on the molecular orbital of cluster. When the cluster itself is achiral, as in the case of a regular tetrahedron, the effective model becomes achiral. Thus, a chiral site symmetry does not necessarily imply a chiral effective cluster degree of freedom: an achiral cluster, such as a regular tetrahedron, does not realize the staggered-chirality scenario considered here. Thus, the local site symmetry alone does not determine whether the effective cluster model is chiral or not. We do not exclude such cases from Tables~\ref{table:tbl3}, ~\ref{table:tbl1}, and \ref{table:tbl2},  because determining whether
a given set of atoms forms an effective chiral cluster requires material-specific structural information.

 The classification is based solely on symmetry. Whether a given material is
actually quasi-one-dimensional depends on its structural parameters and
electronic structure. For example, when  nearest-neighbor sites are those between $+$ and $-$ in our model \eqref{eq:H3d}, the system is regarded as zigzag chains or no longer quasi{-}one-dimensional. In real materials, chains are made of several atoms belonging to different Wyckoff positions, but the present classification considers one Wyckoff position at a time. Even in such cases, the presence of two or more different Wyckoff positions in a chiral chain means that there are no symmetry operations relating the different Wyckoff positions. This means that the cancellation is not enforced by symmetry, which enables one to treat it in a similar manner to the discussions done in this paper.

\begin{table}[t!]
  \caption{List of space groups $\mathcal{G}$ and No. belonging to ${\mathcal G}_L=C_{2h}$ and $D_{2h}$ which allow staggered chiral chains. 
  The listed Wyckoff positions have chiral site symmetries and allow
translation-related sites to form chiral chains 
{along at least one crystallographic direction.}
Candidates with general Wyckoff position with ${\mathcal G}_{\rm loc}=1$ are listed only when the corresponding space group includes only the general Wyckoff position in the list, i.e., $P2_1/c, Pmmn, Pbca$, and $Pnma$. For other space groups, they are omitted since they are trivially candidates. }
  \label{table:tbl3}
  \centering
  \begin{tabular}{p{1cm} p{1.5cm} p{1cm} p{2.8cm} p{1.2cm}}  
  \hline\hline
$\mathcal G_L$ & $\mathcal G$ & No. & Wyckoff & $\mathcal G_{\rm loc}$ \\
\hline\\[-2.5mm]
$C_{2h}$        & $P2/c$ & 13 & $2e$, $2f$& 2 \\

$C_{2h}$        & $P2_1/c$ & 14 & $4e$ & 1 \\

$C_{2h}$        & $C2/c$ & 15 & $4e$ & 2 \\
\hline
$D_{2h}$        & $Pnnn$ & 48 & $2a,2b,2c,2d$ & 222 \\
        & & & $4g,4h,4i,4j,4k,4l$ & 2\\
$D_{2h}$        & $Pccm$ & 49 & $4i,4j,4k,4l$ & 2 \\
$D_{2h}$        & $Pban$ & 50 & $2a,2b,2c,2d$ & 222\\
        & & &$4g,4h,4i,4j,4k,4l$ & 2\\
$D_{2h}$        & $Pmma$ & 51 & $4g,4h$ & 2 \\
$D_{2h}$        & $Pnna$ & 52 & $4c,4d$ & 2 \\
$D_{2h}$        & $Pmna$ & 53 & $4e,4f,4g$ & 2 \\
$D_{2h}$        & $Pcca$ & 54 & $4c,4d,4e$ & 2 \\
$D_{2h}$        & $Pbam$ & 55 & $4e,4f$ & 2 \\
$D_{2h}$        & $Pccn$ & 56 & $4c,4d$ & 2 \\
$D_{2h}$        & $Pbcm$ & 57 & $4c$ & 2 \\
$D_{2h}$        & $Pnnm$ & 58 & $4e,4f$ & 2 \\
$D_{2h}$        & $Pmmn$ & 59 & $8g$ & 1 \\
$D_{2h}$        & $Pbcn$ & 60 & $4c$ & 2 \\
$D_{2h}$        & $Pbca$ & 61 & $8c$ & 1 \\
$D_{2h}$        & $Pnma$ & 62 & $8d$ & 1 \\
$D_{2h}$        & $Cmcm$ & 63 & $8e$ & 2 \\
$D_{2h}$        & $Cmce$ & 64 & $8d,8e$ & 2 \\
$D_{2h}$        & $Cccm$ & 66 & $4a,4b$ & 222 \\
                &             &      & $8g,8h,8i,8j,8k$ & 2\\
$D_{2h}$        & $Cmme$ & 67 & $4a,4b$ & 222\\

                &             &      & $8h,8i,8j,8k,8l$ & 2\\
$D_{2h}$        & $Ccce$ & 68 & $4a,4b$ & 222\\
                &             &      & $8e,8f,8g,8h$ & 2\\
$D_{2h}$        & $Fddd$ & 70 & $8a,8b$ & 222\\
                &             &      & $16e,16f,16g$ & 2\\

$D_{2h}$        & $Ibam$ & 72 & $4a,4b$ & 222\\
                &             &      & $8f,8g,8h,8i$ & 2\\
$D_{2h}$        & $Ibca$ & 73 & $8c,8d,8e$ & 2\\
$D_{2h}$        & $Imma$ & 74 & $8f,8g$ & 2 \\
\hline\hline
  \end{tabular}
\end{table}

Let us explain the case for our model \eqref{eq:H3d}, with $\mathcal G=Cmme$ (No.~67). 
Table~\ref{table:tbl3} shows a list of $\mathcal G$ in monoclinic and orthorhombic space groups. In the space group $Cmme$, there are seven special Wyckoff positions with chiral site symmetry, $4a$, $4b$, and $8h$--$8l$, in addition to the general position $16o$. Our $D_2$ model is based on the $4a$ sites with
$\mathcal G_{\rm loc}=222\,(D_2)$, whereas the distorted-tetrahedron
construction in Fig.~\ref{fig:1}(b) corresponds to a model built from
the general $16o$ positions. In the primitive unit cell, there are two $4a$ sites [$\pm$ in Eq.~\eqref{eq:H3d}], where the local symmetry is $222$. The two $4a$ sites are on the same $ab$ plane and related by the inversion $I$, mirror, and glide operations. Furthermore there is no mirror or glide symmetry interchanging the sites related by primitive translations. Thus, one can conclude that the chain formed by each $4a$ site is regarded as a chiral chain and the sign of $G_0$ must be opposite due to the presence of the improper operations above. 

In Table~\ref{table:tbl5}, we show examples of existing materials belonging to the candidate space groups. {A closely related quasi-one-dimensional example is Li$_{0.9}$Mo$_6$O$_{17}$, for which a staggered Ising-type 
{SOI} has been proposed in a globally centrosymmetric crystal \cite{Platt2016}. The conducting Mo sites are locally noncentrosymmetric but achiral, with the local point-group symmetry $C_s$. Thus, although Li$_{0.9}$Mo$_6$O$_{17}$ provides an important precedent for a quasi-one-dimensional system with staggered 
{SOI}, its local noncentrosymmetricity is distinct from the alternating structural chirality considered here, where the local chirality is represented by the electric-toroidal monopole $G_0$.} We are not aware of an established superconducting material that has
been identified explicitly as an L-NCS system formed by alternating
chiral chains. Several of the listed compounds are superconducting, although clear
quasi-one-dimensional electronic behavior has not been established for
most of them. We note that the list includes materials corresponding to space groups with opposite screw operations such as $3_1$ and $3_2$, which provide a particularly transparent geometrical motif for alternating handedness as marked by $\checkmark$ in the column screw$^\dag$ in Tables~\ref{table:tbl3}--\ref{table:tbl2}. 

We hope that this classification motivates future materials searches and
re-examinations of known compounds from the viewpoint of alternating chirality. As a final comment, we note that there is a class of systems with staggered $G_0$ without inversion symmetry but with mirror or glide symmetries. This class is not included in our list discussed in this paper. Exploring staggered chirality in NCS is an interesting direction for future work.

\begin{table}[t!]
  \caption{
  List of tetragonal space groups $\mathcal{G}$ and No. belonging to ${\mathcal G}_L=C_{4h}$ and $D_{4h}$ which allow staggered chiral chains parallel to the $\bm{c}$ axis. The listed Wyckoff positions have chiral site symmetries and allow translation-related sites to form chiral chains. Candidates with general Wyckoff position with ${\mathcal G}_{\rm loc}=1$ are omitted since they are trivially candidates. The candidates with staggered screw axes $4_1$ and $4_3$ are also indicated in the screw$^\dag$ column.
  }
  \label{table:tbl1}
  \centering
  \begin{tabular}{p{1cm} p{1.5cm} p{1cm} p{2cm} p{1cm} p{1cm}}  
  \hline\hline
$\mathcal G_L$ & $\mathcal G$ & No.& Wyckoff & $\mathcal G_{\rm loc}$ & screw$^\dag$\\
\hline\\[-2.5mm]
$C_{4h}$        & $P4/n$ &  85 & $2c$ & 4 & \\
                &  & & $4f$ & 2  & \\           
$C_{4h}$        & $P4_2/n$ &  86 & $4e$ & 2  & \\
      &  & & $4f$ & $2$  & \\

$C_{4h}$        & $I4_1/a$ &  88 & $8e$ & $2$  & $4_{1,3}$\\
      
      \hline
$D_{4h}$        & $P4/nbm$ &  125 & $2a,2b$ & $422$ & \\
      &  & & $4g$ & $4$ & \\
      &  & & $8i,8j,8k,8l$ & $2$ & \\
$D_{4h}$        & $P4/nnc$ &  126 & $2a,2b$ & $422$ & \\
      &  & & $4e$ & ${4}$\\
      &  & & ${8h,8i},8j$ & $2$  & \\      
$D_{4h}$        & $P4/nmm$ &  129 & $8g,8h$ & $2$  & \\
$D_{4h}$        & $P4/ncc$ &  130 & $8f$ & $2$  & \\
$D_{4h}$        & $P4_2/nbc$ & 133 & $4a,4c$ & $222$  & \\
      &  & & $8f,8i,8j,8h$ & $2$  & \\
$D_{4h}$        & $P4_2/nnm$ &  134 & $4c,4d$ & $222$  & \\
      &  & & $8h$ & $2$  & \\
      &  & & $8i,8j,8k,8l$ & $2$  & \\      
$D_{4h}$        & $P4_2/nmc$ &  137 & $8f$ & $2$  & \\
$D_{4h}$        & $P4_2/ncm$ &  138 & $8g,8h$ & $2$ & \\
$D_{4h}$        & $I4_1/amd$ &  141 & $16f,16g$ & $2$ & $4_{1,3}$\\
$D_{4h}$        & $I4_1/acd$ &  142  & $16e,16f$ & $2$ & $4_{1,3}$\\
      \hline\hline
  \end{tabular}
\end{table}

\begin{table}[ht]
  \caption{
  List of trigonal space groups $\mathcal{G}$ and No. belonging to ${\mathcal G}_L=C_{3i}$ and $D_{3d}$ which allow staggered chiral chains parallel to the $\bm{c}$ axis. The listed Wyckoff positions have chiral site symmetries and allow translation-related sites to form chiral chains. Candidates with general Wyckoff position with ${\mathcal G}_{\rm loc}=1$ are listed only when the corresponding space group includes only the general Wyckoff position in the list, i.e., $R\bar{3}$. For other space groups, they are omitted since they are trivially candidates. The candidates with staggered screw axes $3_1$ and $3_2$ are also indicated in the screw$^\dag$ column.
  There are no candidates in $C_{6h}$ and $D_{6h}$ due to the horizontal mirror symmetry.
  }
  \label{table:tbl2}
  \centering
  \begin{tabular}{p{1cm} p{1.5cm} p{1cm} p{2cm} p{1cm} p{1cm}}
  \hline\hline
$\mathcal G_L$ & $\mathcal G$ & No. & Wyckoff & $\mathcal G_{\rm loc}$ & screw$^\dag$\\
\hline\\[-2.5mm]
$C_{3i}$        & $P\bar{3}$ &  147 &  $2d$ & $3$ &\\

$C_{3i}$        & $R\bar{3}$ & 148 & $18f$ & $1$  & $3_{1,2}$ \\
\hline
$D_{3d}$        & $P\bar{3}1m$ &  162 & $2c,2d$ & $32$ &\\
                &               &           & $4h$ & $3$&\\
                &               &           & $6i,6j$ & $2$&\\               
$D_{3d}$        & $P\bar{3}1c$ &  163 & $2c,2d$ & $32$&\\
                &               &           & $4f$ & $3$&\\
                &                &          & $6h$ & $2$&\\
$D_{3d}$        & $P\bar{3}m1$ & 164 & $6g,6h$ & $2$&\\
$D_{3d}$        & $P\bar{3}c1$ & 165 & $6f$ & $2$&\\
$D_{3d}$        & $R\bar{3}m$  & 166 & $18f,18g$ & $2$ & $3_{1,2}$\\
$D_{3d}$        & $R\bar{3}c$  &  167 & $18e$ & $2$ & $3_{1,2}$ \\
      \hline\hline

  \end{tabular}
\end{table}

\begin{table}[ht]
  \caption{
    Metallic and superconducting compounds in the space groups considered here.
    In the Q1D column, $\checkmark$ denotes a well-established quasi-one-dimensional
    electronic character, while $\triangle$ denotes a primarily structural
    one-dimensional character for which electronic quasi-one-dimensionality
    has not been established.
  }
  \label{table:tbl5}
  \centering
  \small
  \setlength{\tabcolsep}{4pt}
  \renewcommand{\arraystretch}{1.1}
  \begin{tabularx}{\linewidth}{
    >{\centering\arraybackslash}c
    >{\centering\arraybackslash}c
    >{\centering\arraybackslash}c
    >{\centering\arraybackslash}c
    >{\centering\arraybackslash}c
    >{\centering\arraybackslash}c
    >{\raggedright\arraybackslash}X
  }
  \hline\hline
  $\mathcal G_L$
  & $\mathcal G$
  & No.
  & SC
  & Q1D
  & Materials
  \\ \hline

  $D_{2h}$
  & $Pmma$
  & 51
  & $\checkmark$
  & --
  & NbRuB \cite{Xie2015NbRuB}
  \\

  $D_{2h}$
  & $Pbam$
  & 55
  & --
  & $\checkmark$
  & CeCo$_2$Ga$_8$ \cite{Wang2017CeCo2Ga8}
  \\

  $D_{2h}$
  & $Pbam$
  & 55
  & $\checkmark$
  & $\checkmark^{\rm{a}}$
  & TaRuB \cite{Zheng2015TaRuB}
  \\

  $D_{2h}$
  & $Cmcm$
  & 63
  & $\checkmark$
  & $\triangle$
  & LaHg$_{6.4}$ \cite{Prots2022LaHg64}
  \\

  $D_{2h}$
  & $Cmme$
  & 67
  & $\checkmark$
  & --
  & LaPd$_2$Al$_{2-x}$Ga$_x^{\rm{b}}$\cite{Klicpera2014LaPdSC,Dolezal2019Structural}
  \\

  $C_{4h}$
  & $P4/n$
  & 85
  & --
  & $\checkmark$
  & BaRu$_6$O$_{12}$ \cite{Mao2003BaRu6O12}
  \\

  $C_{4h}$
  & $I4_1/a$
  & 88
  & $\checkmark$
  & --
  & Ba$_5$Ir$_7$Ge$_4$ \cite{Koshinuma2025Ba5Ir7Ge4}
  \\

  $D_{4h}$
  & $I4_1/amd$
  & 141
  & $\checkmark$
  & --
  & SrGe$_{2-\delta}$ \cite{Iyo2017SrGe2}
  \\

  $D_{4h}$
  & $I4_1/acd$
  & 142
  & $\checkmark$
  & --
  & $\beta$-IrSn$_4$ \cite{Tran2013IrSn4,Nazir-2024}\\

  $D_{3d}$
  & $R\bar{3}m$
  & 166
  & $\checkmark$
  & --
  & 6R-SnNbSe$_2$\cite{Yadav2025SnNbSe2}
  \\

  $D_{3d}$
  & $R\bar{3}c$
  & 167
  & $\checkmark$
  & --
  & {Mo cluster$^{\rm c}$} \cite{Picard2000MoCluster}\\
  \hline\hline
\multicolumn{7}{l}{ $^{\rm{a}}$from density functional theory} \\
\multicolumn{7}{l}{ $^{\rm{b}}$orthorhombic low-$T$ phase} \\
\multicolumn{7}{l}{ $^{\rm c}$Rb$_{2n}$(Mo$_9$S$_{11}$)(Mo$_{6n}$S$_{6n+2}$) for $n=1$--$4$}
  \end{tabularx}
\end{table}

\section{Summary}\label{sec:Summary}
We have demonstrated that a chain network with staggered electric-toroidal
monopoles $G_0$ provides a platform for locally noncentrosymmetric
superconductivity with a pronounced field-direction dependence.
For magnetic fields perpendicular to the chains, a chain-odd PDW state
with $S_z=0$ triplet character is stabilized, whereas fields parallel
to the chains favor finite-$\qq$ superconductivity through the
quasi-one-dimensional Fermi-surface geometry.
The underlying mechanism is the sign-alternating Ising-type spin--orbit
interaction associated with staggered $\Gzero$.
These results establish staggered chirality as an alternative route to
unconventional superconducting states beyond conventional Rashba- and
Dresselhaus-type settings.

\begin{acknowledgments}
 This work was supported by JSPS KAKENHI 
(Grant No.~JP23K20824, No.~JP23H04866, No.~JP23H04869, No.~JP26H00618, and No.~JP26K17075). 
\end{acknowledgments}
%
%
\appendix

\section{Single-particle wavefunctions for $h$ along the $z$ direction}\label{app:A}
We discuss the single-particle wavefunction for $\mathcal{H}_{\pp\sigma}$. The eigenvector $\bm{u}_{\pp n\sigma}=\hspace{0.1mm}^{\rm T}(x_{\pp n\sigma}^+,x_{\pp n\sigma}^-)$, where $^{\rm T}$ indicates the transpose, satisfies Eq.~(\ref{eq:eigenvalueq}) and $x_{\pp n\sigma}^{+}$ and $x_{\pp n\sigma}^{-}$ satisfy 
\begin{align}
	\Big[G_\pp\sigma +(-1)^nA_\pp\Big]x^+_{\pp n\sigma}=-T_\pp \theta_\pp^* x^-_{\pp n\sigma},\label{eq:appA1}
\end{align}
where $G_\pp$, $T_\pp$, and $A_\pp$ are defined in Eqs.~\eqref{eq:ZG}, \eqref{eq:T}, and \eqref{eq:eigenvalueq}, respectively.
The solutions of Eq.~\eqref{eq:appA1} are 
\begin{align}
	\bm{u}_{\pp,1\up}&=\frac{1}{N_{\pp,1}}\begin{bmatrix}
		T_\pp \theta_\pp^*\\
		A_\pp -G_\pp
	\end{bmatrix},\quad 
	\bm{u}_{\pp,2\up}=\frac{1}{N_{\pp,2}}\begin{bmatrix}
		-T_\pp \theta_\pp^*\\
		A_\pp +G_\pp
	\end{bmatrix},\\
	\bm{u}_{\pp,1\dw}&=\frac{1}{N_{\pp,2}}\begin{bmatrix}
		T_\pp \theta_\pp^*\\
		A_\pp +G_\pp
	\end{bmatrix},\quad 
	\bm{u}_{\pp,2\dw}=\frac{1}{N_{\pp,1}}\begin{bmatrix}
		-T_\pp \theta_\pp^*\\
		A_\pp -G_\pp
	\end{bmatrix}.
	\end{align}
	Here, the normalization factors are 
	\begin{align}
		N_{\pp,1}^2=2A_\pp (A_\pp -G_\pp),\quad  N_{\pp,2}^2=2A_\pp (A_\pp +G_\pp) =N_{-\pp,1}^2.
	\end{align}
The following relations are useful to derive various expressions in the Cooper pair interactions e.g., in Eq.~(\ref{eq:Vppqmm}), 
\begin{align}
	\frac{T_\pp^2}{N_{\pp,1}^2}&=\frac{1}{2}\left(1+\frac{G_\pp}{A_\pp}\right)\equiv \frac{1}{2}\left(1+\eta_\pp\right),
\label{eq:T_N}\\
	\frac{T_\pp^2}{N_{\pp,2}^2}&=\frac{1}{2}\left(1-\frac{G_\pp}{A_\pp}\right)= \frac{1}{2}\left(1-\eta_\pp\right),
\label{eq:T_N2}\\
	\frac{(A_\pp-G_\pp)^2}{N_{\pp,1}^2}&=1-\frac{T_\pp^2}{N_{\pp,1}^2}=\frac{1}{2}\left(1-\eta_\pp\right),\\
	\frac{(A_\pp+G_\pp)^2}{N_{\pp,2}^2}&=1{-}\frac{T_\pp^2}{N_{\pp,2}^2}=\frac{1}{2}\left(1+\eta_\pp\right).
	\end{align}
See also Table~\ref{tbl:form} for the expressions of $(U_{\pp,m}^{\sigma s})_\lambda$.
%
%
\section{Single-particle wavefunctions for $h$ along the $x$ direction}\label{app:B}
We consider a magnetic field in the $xy$ plane. 
Without loss of generality, we take the field along the $x$ direction,
since the spin Hamiltonian is isotropic within the $xy$ plane. The Zeeman term reads 
 \begin{align}
 	H_x=&-h_x \sum_{\pp}\sum_{\lambda=\pm} (a^\dag_{\pp,\lambda,\uparrow}a_{\pp,\lambda,\dw}+a^\dag_{\pp,\lambda,\dw }a_{\pp,\lambda,\up })\nn
 	=&
 	-h_x \sum_{\pp,mn}\sum_{\lambda=\pm} \Big[
 	({\bm u}_{\pp,m,\up})_{\lambda}	
	({\bm u}_{\pp,n,\dw})^*_{\lambda}
	b^\dag_{\pp,m,\up}
	b_{\pp,n,\dw}\nn
	&+
	({\bm u}_{\pp,m,\dw})_{\lambda}	
	({\bm u}_{\pp,n,\up })^*_{\lambda}
	b^\dag_{\pp,m,\dw }
	b_{\pp,n,\up }
	\Big].
 \end{align} 
Introducing $\pp$ dependent fields $h'_x(\pp)$ and $[h''_x(\pp)]^2=h_x^2-[h'_x(\pp)]^2$ as 
 \begin{align}
 	\frac{h'_x(\pp)}{h_x}\equiv &\sum_{\lambda}({\bm u}_{\pp,m,\up})_{\lambda}	
	({\bm u}_{\pp,m,\dw})^*_{\lambda}=\left|\frac{T_\pp}{A_\pp}\right|\quad (m=1,2),\\
	\frac{h''_x(\pp)}{h_x}\equiv &\sum_{\lambda}({\bm u}_{\pp,2,\up})_{\lambda}
	({\bm u}_{\pp,1,\dw})^*_{\lambda}=\frac{G_\pp}{A_\pp}=\eta_\pp,\\
	&\sum_{\lambda}({\bm u}_{\pp,1,\up})_{\lambda}	
	({\bm u}_{\pp,2,\dw})^*_{\lambda}=-\eta_\pp=-\frac{h''_x(\pp)}{h_x},
 \end{align}
 we obtain the matrix form of the non-interacting part as 
 \begin{align}
 	H_{\pp}=\vec{b}_{\pp}^\dag \begin{bmatrix}
 		\xi^\parallel_{\pp,1,\uparrow} & -h'_{x}(\pp) & 0 & h''_x(\pp)\\
 		-h'_{x}(\pp) & \xi^\parallel_{\pp,1,\dw} & {-}h''_x(\pp) & 0\\
 		0 & {-}h''_x(\pp) & \xi^\parallel_{\pp,2,\up} & -h'_x(\pp) \\
 		h''_x(\pp) & 0 & -h'_x(\pp) & \xi^\parallel_{\pp,2,\dw}
 	\end{bmatrix}\vec{b}_\pp
 \end{align}
 Here, $\vec{b}_\pp^\dag\equiv \hspace{-0.4mm}^{\rm T}(b_{\pp,1,\up}^\dag,
		b_{\pp,1,\dw}^\dag,
		b_{\pp,2,\up}^\dag,
		b_{\pp,2,\dw}^\dag)$ and this expression is valid even for $h\ne 0$. Note that $b_{\pp,n,\sigma}$ is the band basis. 
The eigenvalues are 
\begin{align}
	\xi_{\pp}=-2Z_{\pp} \pm 
	\sqrt{ |\bar{\bm{h}}|^2 +4A_\pp^2 \pm 
	4A_\pp|\bar{\bm{h}}| +h''_x(\pp)^2  }.
\end{align}
with $\bar{\bm{h}}\equiv (h'_x(\pp),0,h)$.

{For a purely in-plane field, we set the longitudinal component $h=0$ while keeping $h_x\ne0$.}
\begin{align}
H_{\perp}&=\sum_{\pp}\sum_{n=1,2}\sum_{\sigma=\pm} \xi^\perp_{\pp,n,\sigma} c_{\pp,n,\sigma}^\dag c_{\pp,n,\sigma},\\
	\xi^\perp_{\pp,n\pm}&= -2Z_\pp+(-1)^n D^{\pm}_{\pp},\\
	D_{\pp}^\pm &=\sqrt{h_x^2+4A_\pp^2\pm 4|T_\pp||h_x|}. 
\end{align}
Here, $n=1,2$ is the band index. 
The eigenvectors $\bm{v}_{\pp,n,\sigma}$'s  for $h=0$ are 
\begin{align}
	\xi^\perp_{\pp,1-}&=-2Z_\pp-D_\pp^-:\ \bm{v}_{\pp,1,-}=
	\frac{1}{{\mathcal N}^-_{\pp}}
	\begin{bmatrix}
B_\pp^- -h'_x(\pp)\\
-B_\pp^-+h'_x(\pp)\\
-h''_x(\pp)\\
-h''_x(\pp)
	\end{bmatrix},	\label{eq:Beigen1}\\
	\xi^\perp_{\pp,1+}&=-2Z_\pp-D_\pp^+:\ \bm{v}_{\pp,1,+}=
	\frac{1}{{\mathcal N}^+_{\pp}}
	\begin{bmatrix}
B_\pp^++h'_x(\pp)\\
B_\pp^++h'_x(\pp)\\
h''_x(\pp)\\
-h''_x(\pp)
	\end{bmatrix},	\label{eq:Beigen2}	\\	
	\xi^\perp_{\pp,2-}&=-2Z_\pp+D_\pp^-:\ \bm{v}_{\pp,2,-}=
	\frac{1}{{\mathcal N}^-_{\pp}}
	\begin{bmatrix}
+h''_x(\pp)\\
-h''_x(\pp)\\
B_\pp^--h'_x(\pp)\\
B_\pp^--h'_x(\pp)
	\end{bmatrix},	\label{eq:Beigen3}\\		
	\xi^\perp_{\pp,2+}&=-2Z_\pp+D_\pp^+:\ \bm{v}_{\pp,2,+}=
	\frac{1}{{\mathcal N}^+_{\pp}}
	\begin{bmatrix}
h''_x(\pp)\\
h''_x(\pp)\\
-B_\pp^+ -h'_x(\pp)\\
B_\pp^++h'_x(\pp)
	\end{bmatrix}.	\label{eq:Beigen4}
\end{align}
Here, $B_\pp^\pm\equiv 2A_\pp +D_\pp^{\pm}$ and the normalization factors are 
\begin{align}
	|\mathcal{N}_\pp^-|^2=4D^-_\pp[ B_\pp^--h'_x(\pp)],\quad 
		|\mathcal{N}_\pp^+|^2=4D^+_\pp[ B_\pp^++h'_x(\pp)]. 
\end{align}  
Note that $D^\pm_\pp \to 2A_\pp$, $|{\mathcal N}_{\pp}^\pm|^2=32A_\pp^2$ for $h_x\to 0$ and 
\begin{align}
	\bm{v}_{\pp,1,-}&=\frac{1}{\sqrt{2}}\begin{bmatrix}
		1 \\ -1 \\ 0 \\ 0
	\end{bmatrix},\quad 
	\bm{v}_{\pp,1,+}=\frac{1}{\sqrt{2}}\begin{bmatrix}
		1 \\ 1 \\ 0 \\ 0
	\end{bmatrix},\\
	\bm{v}_{\pp,2,-}&=\frac{1}{\sqrt{2}}\begin{bmatrix}
		0 \\ 0 \\ 1 \\ 1
	\end{bmatrix},\quad 	
	\bm{v}_{\pp,2,+}=\frac{1}{\sqrt{2}}\begin{bmatrix}
		0 \\ 0 \\ -1 \\ 1
	\end{bmatrix}.	
\end{align}

The relation between the Bloch bases $c_{\pp,n,\pm}(n=1,2)$ and $b_{\pp,n,\pm}(n=1,2)$ for $h=h_x=0$ is given by 
\begin{align}
	\vec{c}_\pp&\equiv 
		\begin{bmatrix}
       c_{\pp,1,-}\\ 
       c_{\pp,1,+}\\
       c_{\pp,2,-}\\
       c_{\pp,2,+} 
       \end{bmatrix}
	=	
	\begin{bmatrix}
	\bm{v}_{\pp,1,-}^\dag\\
	\bm{v}_{\pp,1,+}^\dag\\
	\bm{v}_{\pp,2,-}^\dag\\
	\bm{v}_{\pp,2,+}^\dag		
	\end{bmatrix}\vec{b}_\pp,
\end{align}
and $b_{\pp,n,\pm}(n=1,2)$'s are represented by the sublattice bases $a_{\pp,\lambda,\sigma}$'s $(\lambda=\pm)$ as 
\begin{align}	
	\vec{b}_\pp&=
	\begin{bmatrix}
		({\bm u}_{\pp,1,\up})_+^* & 0 & ({\bm u}_{\pp,1,\up})_-^* & 0\\
		0 &({\bm u}_{\pp,1,\dw})_+^* & 0 & ({\bm u}_{\pp,1,\dw})_-^*\\		
		({\bm u}_{\pp,2,\up})_+^* & 0 & ({\bm u}_{\pp,2,\up })_-^* & 0\\
		0 & ({\bm u}_{\pp,2,\dw})_+^* & 0 & ({\bm u}_{\pp,2,\dw})_-^* 
	\end{bmatrix} \vec{a}_\pp.
\end{align}

\section{Linearized gap equation for $h$ along the $x$ direction}
\label{app:C}

When the magnetic field is along the $x$ direction, the single-particle  Green's function $\mathcal G_{\pp}(\tau)$ generally possesses interband and interspin components. Note that 
the ``band'' index here refers to the zero-field band index. Thus, we define the imaginary time $\tau$ Green's function as 
\begin{align}
{\mathcal G}_{\pp,mm'ss'}(\tau)&\equiv -\langle T_\tau b_{\pp m s}(\tau)b^\dag_{\pp m' s'}(0)\rangle\nn
&=\sum_{n,\sigma} (\bm{v}_{\pp,n,\sigma})_{ms}(\bm{v}_{\pp,n,\sigma})_{m's'}^*{\mathcal G}_{\pp,n,\sigma}(\tau),
\end{align}
where $T_\tau$ indicates the time-order product and the Green's function in the band basis is given by 
\begin{align}
{\mathcal G}_{\pp,n,\sigma}(\tau)\equiv -\langle T_\tau c_{\pp n \sigma}(\tau)c^\dag_{\pp n \sigma}(0)\rangle.
\end{align}
Thus, the Matsubara Green's function with $\omega_\ell\equiv (2\ell+1)\pi /\beta$ ($\ell$ is an integer and $\beta$ is the inverse temperature $T$) is given by 
\begin{align}
{\mathcal G}_{\pp,mm'ss'}(i\omega_\ell)&=\int_0^{\beta}d\tau {\mathcal G}_{\pp,mm'ss'}(\tau)e^{i\omega_\ell\tau}\nn
&=\sum_{n,\sigma} \frac{(\bm{v}_{\pp,n,\sigma})_{ms}(\bm{v}_{\pp,n,\sigma})_{m's'}^*}{i\omega_\ell -\xi^\perp_{\pp,n\sigma}}.
\end{align}

For discussing SC, we define the anomalous Green's function
\begin{align}
	\mathcal F_{\pp \qq m}^{\sigma s}(\tau)&\equiv \langle T_\tau b_{-\pp+\qq m s}(\tau)b_{\pp m \sigma}(0) \rangle. 
\end{align}

\onecolumngrid
Neglecting the inter-band Cooper pairs, the anomalous Green's function in the weak-coupling approximation can be calculated as 
\begin{align}
	\mathcal F_{\pp \qq m}^{\sigma s}(\tau)&=-\int \!\!d\tau' \frac{1}{N}\!\!\!\!
	\sum_{\substack{\kk\kk'\bm{Q} \\ nn' \rho\rho'rr'}}\!\!\!
V_{\kk\kk'\bm{Q} nn'}^{\rho\rho'rr'}\langle T_\tau b_{-\pp+\qq m s}(\tau)
b_{\kk n\rho}^\dag(\tau')b_{-\kk+\bm{Q} nr}^\dag(\tau')b_{\pp m \sigma}(0) 
b_{-\kk'+\bm{Q} n'r'}(\tau')
	b_{\kk'n'\rho'}(\tau') \rangle\nn
&=\int \!\!d\tau' \frac{1}{N}
	\sum_{\substack{\kk' nn' \rho\rho' rr'}}
\Big[V_{-\pp+\qq\kk'\qq nn'}^{\rho\rho' r r'}
\mathcal{G}^0_{-\pp+\qq, mn, s\rho}(\tau-\tau')\mathcal{G}^0_{\pp , mn, \sigma r}(-\tau')\nn
&\hspace{3cm}-V_{\pp\kk'\qq nn'}^{\rho\rho'r r'}
\mathcal{G}^0_{-\pp+\qq, mn, sr}(\tau-\tau')\mathcal{G}^0_{\pp, mn, \sigma \rho}(-\tau')
\Big]{\mathcal F}_{\kk' \qq n'}^{\rho' r'}(0+)\nn
&=\frac{T}{N}\sum_{i\omega_\ell}
	\sum_{\kk' nn' \rho\rho' rr'}
\Big[V_{-\pp+\qq\kk'\qq nn'}^{r\rho'\rho r'}-V_{\pp\kk'\qq nn'}^{\rho\rho'r r'}\Big]
\mathcal{G}^0_{-\pp+\qq, mn, sr}(-i\omega_\ell)\mathcal{G}^0_{\pp, mn, \sigma\rho }(i\omega_\ell){\mathcal F}_{\kk' \qq n'}^{\rho' r'}(0+)e^{i\omega_\ell \tau}.
\end{align}
The Matsubara frequency summation is carried out as follows.
\begin{align}
	{\mathcal T}_{\pp\qq,mn}^{\sigma\rho,sr}&\equiv T\sum_{i\omega_\ell}{\mathcal G}_{-\pp+\qq,mn,sr}(-i\omega_\ell){\mathcal G}_{\pp,mn,\sigma\rho}(i\omega_\ell)\nn
	&=T\sum_{i\omega_\ell}\sum_{n',\sigma'} \frac{(\bm{v}_{-\pp+\qq, n'\sigma'})_{ms}(\bm{v}_{-\pp+\qq, n'\sigma'})_{nr}^*}{-i\omega_\ell -\xi^\perp_{-\pp+\qq,n'\sigma'}}
\sum_{n'',\sigma''} \frac{(\bm{v}_{\pp, n''\sigma''})_{m\sigma}(\bm{v}_{\pp, n''\sigma''})_{n\rho}^*}{i\omega_\ell -\xi^\perp_{\pp,n''\sigma''}}\nn
&=\frac{1}{2}
\sum_{n'n'',\sigma'\sigma''}\!\!\!\!\!
\frac{(\bm{v}_{-\pp+\qq,n'\sigma'})_{ms}(\bm{v}_{-\pp+\qq,n'\sigma'})_{nr}^*(\bm{v}_{\pp,n''\sigma''})_{m\sigma}(\bm{v}_{\pp,n''\sigma''})_{n\rho}^*}{\xi^\perp_{-\pp+\qq,n',\sigma'}+\xi^\perp_{\pp,n'',\sigma''}}
\left[ {\rm tanh}\left(\frac{\xi^\perp_{\pp,n'',\sigma''}}{2T}\right)
+
{\rm tanh}\left(\frac{\xi^\perp_{-\pp+\qq,n',\sigma'}}{2T}\right)\right]\nn
&={\mathcal T}_{-\pp+\qq \qq,mn}^{sr,\sigma\rho}. \label{eq:Taufac}
\end{align}
Using Eq.~(\ref{eq:Taufac}), we obtain  
\begin{align}
\mathcal F_{\pp \qq m}^{\sigma s}(0+)&=\sum_{n,\rho r}{\mathcal T}_{\pp\qq,mn}^{\sigma\rho,sr}\frac{1}{N}\sum_{\kk' n' \rho'r'}
\Big[V_{-\pp+\qq\kk'\qq nn'}^{r\rho'\rho r'}-V_{\pp\kk'\qq nn'}^{\rho\rho'r r'}\Big]{\mathcal F}_{\kk' \qq n'}^{\rho' r'}(0+)\equiv 
\sum_{n,\rho r}{\mathcal T}_{\pp\qq,mn}^{\sigma\rho,sr}\Delta_{\pp\qq n}^{\rho r},
\end{align}
and thus, the gap equation reads 
\begin{align}
\Delta_{\pp\qq m}^{\sigma s}&=\frac{1}{N}\sum_{\kk n \sigma' s'}
\Big[V_{-\pp+\qq\kk\qq mn}^{s\sigma'\sigma s'}-V_{\pp\kk\qq mn}^{\sigma\sigma' s s'}\Big]\sum_{n'\sigma''s''}{\mathcal T}_{\kk\qq,nn'}^{\sigma'\sigma'' s's''}{\Delta}_{\kk \qq n'}^{\sigma'' s''}.
\end{align}
When only one band, labeled by $m$, crosses the Fermi level, we obtain
\begin{align}
 \Delta_{\pp\qq m}^{\sigma s}&=\frac{1}{N}\sum_{\kk \sigma' s'}
\Big[V_{-\pp+\qq\kk\qq mm}^{s\sigma'\sigma s'}-V_{\pp\kk\qq mm}^{\sigma\sigma' s s'}\Big]\sum_{\sigma''s''}{\mathcal T}_{\kk\qq,mm}^{\sigma'\sigma'' s's''}{\Delta}_{\kk \qq m}^{\sigma'' s''}.\label{eq:gapEq2}
\end{align}

\section{Finite size effects}\label{app:FS}
\begin{figure}[b!]
\vspace{0.4cm}
\begin{center}
\includegraphics[width=0.5\textwidth]{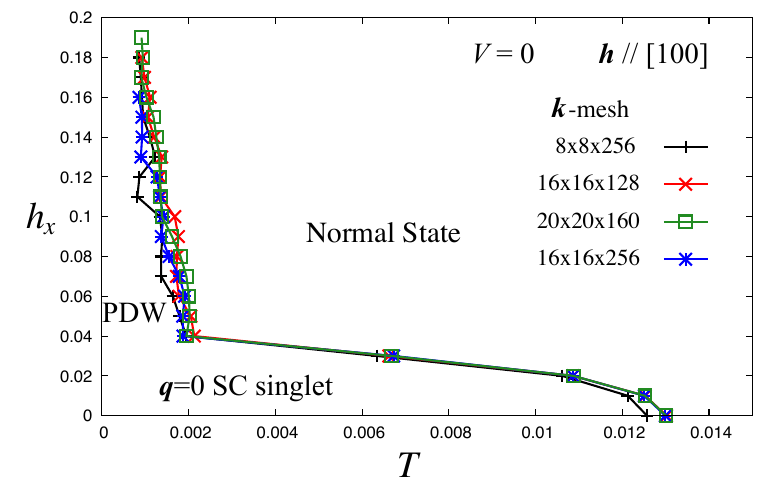}
\end{center}

\caption{$T$--$\bm{h}$ phase diagram for $\bm{h}\parallel[100]$ and $V=0$ with several $\bm{k}$ meshes. $t_x=0.3$, $t_y=0.2$, $g=0.4$, $\mu=-2.1$, $U=-1.06$, and $V=0$.}
\label{fig:9}
\end{figure}

To check the convergence of finite-size calculations, we show the $T-h_x$ phase diagram in Fig.~\ref{fig:9} for various $\kk$-meshes for $\bm{h}=(h_x,0,0)$, $t_x=0.3$, $t_y=0.2$, $g=0.4$, $\mu=-2.1$, $U=-1.06$, and $V=0$. These parameters are the same as those used in Fig.~\ref{fig:6} except $V=0$. Since the transition temperature is suppressed compared with that for $V=-0.3$ in Fig.~\ref{fig:6}, finite-size convergence is slower. Nevertheless, 
we confirm that the $\kk$-mesh $16\times16\times 128$ used in Sec.~\ref{sec:Results} is sufficiently dense for discussing the phase diagram for this parameter set. The relatively large deviations for the $8\times8\times256$ mesh
arise from the insufficient in-plane resolution $N_X=N_Y=8$, which
is needed to resolve the small tubular FSs.

\newpage

\twocolumngrid

\end{document}